%% file: main.tex
\documentclass[10pt,letterpaper]{article}
\usepackage[top=0.85in,left=1.6in,footskip=0.75in]{geometry}

\usepackage{amsmath,amssymb}
\usepackage{dsfont}
\usepackage[OT1]{fontenc}
\usepackage{changepage}

\usepackage[utf8x]{inputenc}

\usepackage{textcomp,marvosym}

\usepackage{cite}

\usepackage{xr-hyper} 
\usepackage{nameref,hyperref,soul}

\makeatletter
\newcommand*{\addFileDependency}[1]{%
  \typeout{(#1)}%
  \@addtofilelist{#1}%
  \IfFileExists{#1}{}{\typeout{No file #1.}}%
}
\makeatother

\makeatletter
\makeatother

\usepackage[right]{lineno}

\usepackage{microtype}
\DisableLigatures[f]{encoding = *, family = * }

\usepackage[table]{xcolor}

\usepackage{array}

\usepackage{caption,tabularx,booktabs}

\newcolumntype{+}{!{\vrule width 2pt}}

\newlength\savedwidth

\usepackage[aboveskip=1pt,labelfont=bf,font=small,labelsep=period,singlelinecheck=off]{caption}

\makeatletter
\renewcommand{\@biblabel}[1]{\quad#1.}
\makeatother

\usepackage{lastpage,fancyhdr,graphicx}
\usepackage{epstopdf}
\begin{document}
\vspace*{0.2in}

\begin{flushleft}
{\Large
\textbf\newline{\textbf{Structural heterogeneity and learning in artificial neural networks}}
}
\newline
\\
Adrien Pontlevy\textsuperscript{1},
Fabrizio de Vico Fallani\textsuperscript{1,*}
\\
\bigskip
\textbf{1} Sorbonne University, Paris Brain Institute (ICM), CNRS, Inria, Inserm, AP-HP, Pitie-Salpetriere Hospital, Paris, France
\\
\bigskip

%
%
%



* corresponding author: fabrizio.de-vico-fallani@inria.fr

\end{flushleft}
\bigskip

\section*{Abstract}

\begin{small}
Understanding how artificial neural networks achieve performance is crucial for developing more efficient, interpretable, and biologically compatible learning systems. 
Recent evidence suggests that learning induces network heterogeneity, particularly in the distribution of the strongest connections.
However, whether inducing such heterogeneity from scratch can recapitulate the conditions for learning is poorly understood.

Here, we address this fundamental question through the lens of percolation theory. 
We first show that in layered networks the critical connection density at which the largest connected component emerges scales as $n^{-\gamma}$ with the number of neurons per layer $n$. This threshold decays faster in multilayer perceptrons trained on MNIST ($\gamma \sim 1.6$) than in random networks ($\gamma = 1$). 
Trained networks therefore form largest components at lower densities and we show that this threshold can predict the sparsity level at which learning begins. Networks grown by preferential edge attachment, which favors heterogeneous connectivity, likewise exhibit an earlier emergence of both the largest component and performance as compared to random counterparts.
Taken together, these findings reveal that network learning shapes structural heterogeneity, and that such heterogeneity alone enables efficient learning.

\end{small}


\newpage

\section*{Introduction}
Artificial neural networks (ANNs) now achieve remarkable performance across a wide range of tasks, yet how their connectivity gives rise to functional behavior remains poorly understood.
Network science offers a natural framework for addressing this question by relating collective properties of neural networks to the organization of their underlying connections \cite{sulyok,Testolin2020,Zambra2020,LaMalfa2021,Stier2019,Scabini2023}, similarly to approaches developed in network neuroscience \cite{Presigny2022,Bassett2017,damicelli}. 
In particular, learning can produce highly heterogeneous parameter distributions \cite{Martin2021NatCom,Gurbuzbalaban2021}, suggesting that only a subset of connections may form a functionally important structural backbone. Indeed, pruning studies have shown that large fractions of the connections of trained networks can be removed while preserving substantial performance \cite{hoefler2021sparsitydeeplearningpruning}. Such sparse subnetworks can exhibit heterogeneous degree and strength distributions and an enhanced organization of paths between input and output units \cite{Kang2025,Mocanu2018,Feng2024}. 

Most of what is known about this backbone comes from pruning. Classical pruning methods identify connections to remove from a trained network using weight magnitude or sensitivity criteria based on the loss and its Hessian \cite{LeCun1990,Hassibi1993,Han2015}. Dynamic sparse training instead rewires connections during learning while approximately preserving the total number of edges \cite{Mocanu2018, Evci2020, Bellec2018DeepR,Zhang2024CHT}. 
Other approaches construct sparse architectures at initialization using local sensitivity \cite{Lee2019}, global path-based criteria \cite{Tanaka2020}, or random walks connecting input and output units \cite{Patil2021}. 
These approaches demonstrate that sparsifying neural networks isolates heterogeneous structures compatible with performance, but they generally rely on learning-derived information or optimization-specific criteria to identify the relevant architecture.
Whether this structural heterogeneity is merely a consequence of learning or instead a driver of performance in its own right remains an open question.

In other words, can heterogeneous connectivity alone promote the emergence of functional behavior? 
Previous evidence showed that heterogeneous topologies can enhance memory abilities in Hopfield networks \cite{stauffer2003efficient,torres2004influence}.
Their application to modern ANNs, however, must account for the intrinsic constraints of layered architectures, where connections are restricted by the feed-forward structure. This raises the question of whether controlled mechanisms for adding connections at fixed network size can generate structural organizations that support large-scale information flow and functional performance. 
Random graph models with preferential attachment mechanisms provide a natural framework for growing heterogeneous networks \cite{Barabasi1999, Price1976} and have been explored as a means to design sparse and efficient ANNs \cite{You2020, Xie2019}. Yet in those works, the network is first grown freely and then mapped into a layered architecture, potentially compromising the original heterogeneity and overall performance.

Here, we investigate these questions from a percolation perspective that respects the layered structure of ANNs from the outset. We first characterize the emergence of the giant connected component in random layered networks and derive the corresponding percolation threshold. 
We then examine correlated percolation in trained multilayer perceptrons (MLPs), relating the organization of the strongest connections to the network performance. 
Finally, we construct layered networks through controlled edge-addition rules, comparing random and preferential attachment while preserving the MLP architectural constraints. 
By measuring the largest component and the number of input-output paths as a function of the connection density, we assess how structural heterogeneity influences the emergence of functional behavior.

\subsection*{Percolation threshold in random layered networks}

We model ANNs as weighted undirected graphs $G$ made of $m$ adjacently connected layers. For the sake of simplicity, we focus on the hidden layers and assume that each layer in $G$ has the same number of nodes $n$ so that the resulting layered graph has $N = nm$ nodes and a maximum of $(m-1)n^2$ edges, or connections.


We consider the emergence of the giant component, defined as the largest connected subgraph that contains a non-vanishing fraction of the $N$ nodes in the thermodynamic limit \cite{stauffer1994introduction}.
In particular, we consider the regime of fixed depth $m$ and large width $n$, a setting that is especially pertinent to neural networks, where the number of layers is typically far smaller than the number of neurons per layer.

Under standard Bernoulli bond percolation, in which each edge is kept independently of its weight with probability $p$, the layered network $G$ can be viewed as an inhomogeneous random graph whose types correspond to the layers~\cite{soderberg2002, bollobas2007}. 
%
%
%
%
%
In this configuration, the expected branching matrix $B$ is an $m \times m$ matrix whose entry $B_{\alpha\beta}$ equals $pn$ when layers $\alpha$ and $\beta$ are adjacent, and $0$ otherwise. This reflects the fact that, on average, each node has $pn$ neighbors in each of its adjacent layers.

As $n \to \infty$ with $pn$ fixed, the theory guarantees that a giant component exists if and only if the spectral radius of $B$ exceeds one~\cite{bollobas2007}. Note that $B = pn \cdot P$, where $P$ is the adjacency matrix of a path graph on $m$ nodes, whose largest eigenvalue is $\lambda_{P}^{max}=2\cos[\pi/(m+1)]$ \cite{brouwer2012spectra}.
Hence, the giant component emerges precisely when $pn \cdot \lambda_{P}^{max} > 1$ (\textbf{Text~\ref{app:threshold}}), giving the critical edge probability or percolation threshold

\begin{equation}
  p_c = \frac{1}{2n\cos[\pi/(m+1)]}.
  \label{eq:pc_fixed_m}
\end{equation}

For large $m$ the factor $1/\cos[\pi/(m+1)] \simeq 1 + \pi^2/[2(m+1)^2]$ only contributes with a small positive multiplying constant, which decreases quadratically with the depth $m$. Hence, for large $m$, the percolation threshold only scales with the inverse of network width, i.e. $p_c \approx 0.5n^{-1}$.
%
Assuming that the edges are independent, Eq.~\eqref{eq:pc_fixed_m} can be recast in terms of connection density which for a layered graph is given by $\rho=\frac{\langle k\rangle m}{2n(m-1)}$. It follows that the critical mean node degree reads
\begin{equation}
    \langle k\rangle_c = \frac{m-1}{m\cos[\pi/(m+1)]} 
    \label{eq:kc_fixed_m}
\end{equation}
which for large $m$ gives $\langle k\rangle_c \approx 1$.

We assessed our theoretical predictions by calculating numerically the percolation thresholds from several synthetically-generated random layered networks. Random networks are here generated using a variant of the Newman-Ziff algorithm~\cite{newman2001} that reproduces Bernoulli percolation exactly (\textbf{Text \ref{app:numerics}}).
To estimate the percolation thresholds we adopted a finite-size scaling approach and evaluated for different network widths $n$ the ratio $R_n$ between the mean sizes of the second and first largest component as a function of the average node degree $\langle k\rangle$ \cite{Margolina1982,daSilva2000,Binder1981}. 

\begin{figure}[h]
  \centering
  \includegraphics[width=\textwidth]{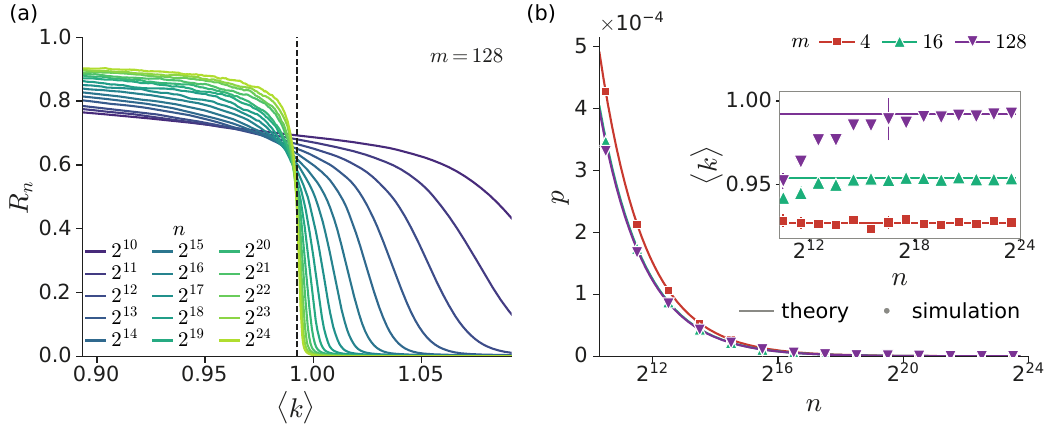}
  
\caption{(a) Ratio $R_n$ [Eq.~\eqref{eq:ratio}] as a function of the mean degree $\langle k \rangle$ for $m = 128$ and widths $n = 2^{10}, \dots, 2^{24}$. The dashed line marks the critical mean degree $\langle k \rangle_c$.
(b) Crossings of $R_n$ and $R_{2n}$ for $m =4$, $16$, and $128$ (symbols), converted into densities 
$p = \langle k \rangle\, m / [2(m-1)\sqrt{2}\,n]$ and plotted against the geometric mean $\sqrt{2}\,n$ of the two widths. Lines show the threshold $p_c$ [Eq.~\eqref{eq:pc_fixed_m}]. Inset: same crossings in terms of the mean degree, finite-size estimates of $\langle k \rangle_{c}$ (symbols) compared with the theoretical prediction (horizontal lines). Error bars are jackknife estimates of the standard error.}
  \label{fig:crossings}
\end{figure}

A finite-size estimate of the percolation threshold $\langle k\rangle_c$ is given by the condition $R_n = R_{2n}$. This is obtained by identifying the related crossing point through linear interpolation of two adjacent values of $\langle k \rangle$.
Results show that in general the estimate of the percolation threshold gets closer to the theoretical value as the number of nodes per layer increases (\textbf{Fig.~\ref{fig:crossings}}, \textbf{Fig.~\ref{fig:S_crossings}}).

Notably, despite the layered nature of the network $R_n$ values stay similar to those obtained in standard Erd\H{o}s--R\'enyi random graphs suggesting the same universality class (\textbf{Fig.~\ref{fig:S_ratio_kc}, Text~\ref{app:crossings}}).
Finally, \textbf{Eqs.~\eqref{eq:pc_fixed_m} and~\eqref{eq:kc_fixed_m}} correctly predict the simulated values for different network depths $m$ and capture the leading order effects for large network depths $m$, i.e. $p_c \approx 0.5n^{-1}$ and $\langle k\rangle_c \approx 1$ (\textbf{Fig.~\ref{fig:crossings}b}).

\subsection*{Largest component in trained multilayer perceptrons}
\label{main:lc_MLP}
In actual ANNs edges carry weights that are updated during training and encode the learned function of the network.
The most influential connections, i.e. those with the largest weight magnitudes $\lvert w_{ij} \rvert$, tend to govern the overall behavior and performance of the system. Magnitude-based pruning exploits this by sparsifying the network through the removal of the weakest edges to achieve parsimonious-yet-efficient systems \cite{Han2015}. 
Here, we ask how the distribution of the strongest edges affects the emergence of the largest connected component and whether the related connection density threshold $\rho_c$ relates to the onset of performance in ANNs.

To this end, we implement a correlated percolation process where we progressively retain an increasing fraction of the strongest connections \cite{Weinrib1983,Gallos2012}. 
Throughout the percolation, we count the number of nodes $N_c$ falling into the largest connected component and consider its relative size $S_c=N_c/N$. In addition, we calculate the number of transversal paths $\Pi_m$ 
from the first to the last hidden layer (\textbf{Text \ref{app:width_observables}}). 
While $S_c$ captures global connectedness of the network, $\Pi_m$ specifically measures whether information can propagate end-to-end through the network, a condition that the existence of a large component alone does not guarantee \cite{Tanaka2020}.
The density threshold $\rho_c$ is identified as the peak of the susceptibility $\chi$, defined as the mean size of finite connected components excluding the largest one. In an infinite random network, $\chi$ diverges at the critical point as clusters spanning all sizes simultaneously emerge \cite{stauffer1994introduction}.
We apply this procedure to MLPs trained on the MNIST dataset with stochastic gradient descent \cite{lecun1998gradient}. We consider $m \in \{ 2, 4, 8 \}$ hidden layers and test different widths ranging from $n=32$ to $n=2048$. Other settings include $40$ epochs with learning rate $0.1$, batch size $128$, and ReLU activation (\textbf{Text \ref{app:width_training}}). 

\begin{figure*}[h]
  \centering
    \includegraphics[width=\textwidth]{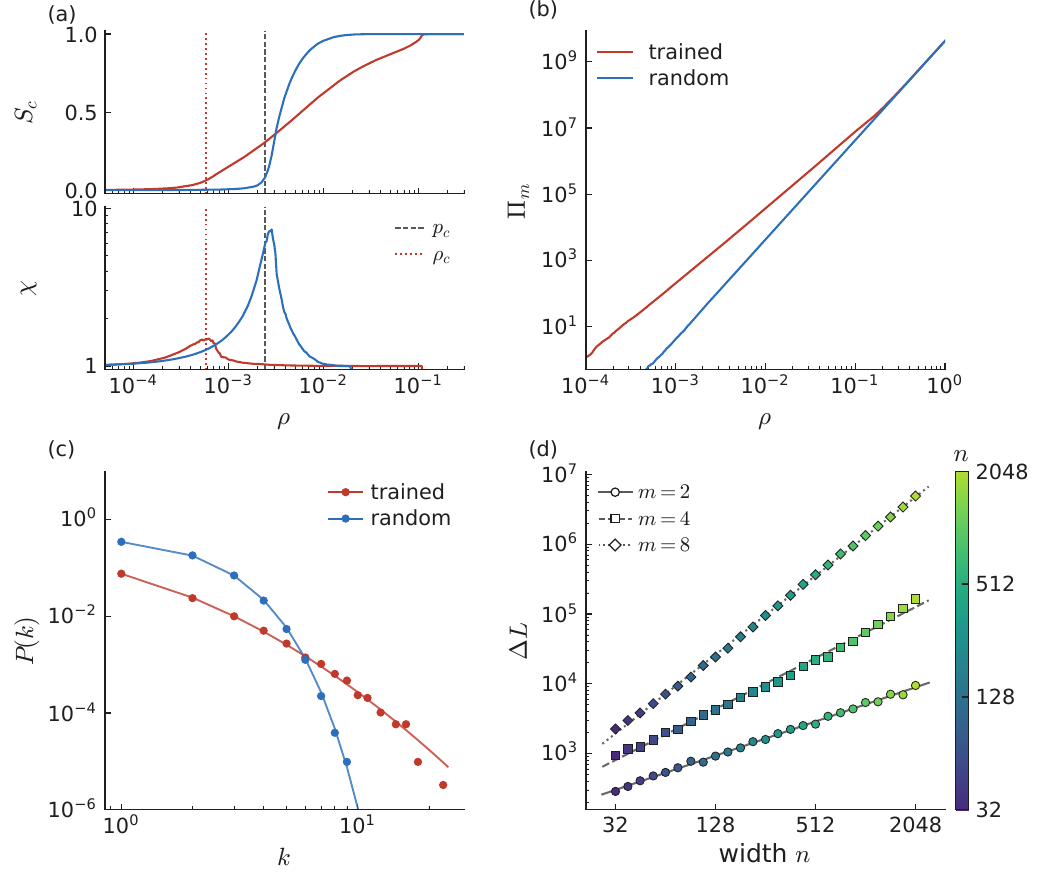}
  \caption{Trained (red) and random (blue) percolation of an MLP with $m = 4$ hidden
    layers of width $n = 256$, as a function of the density $\rho$ of retained
    edges. In (a) and (b),
    lines show means over $100$ networks.
    (a)~Relative size $S_c$ of the largest component (top) and susceptibility
    $\chi$ [Eq.~\eqref{eq:chi}] (bottom). The dashed line marks the theoretical
    threshold $p_c$ 
[Eq.~\eqref{eq:pc_fixed_m}]. The dotted line marks
    $\rho_c = 5.8 \times 10^{-4}$, the density of maximal susceptibility of
    trained percolation (mean over networks).
    (b)~Number $\Pi_{m}$ of directed paths from the first to the last
    hidden layer [Eq.~\eqref{eq:paths}].
    (c)~Degree distribution $P(k)$, each network cut at its own density of
    maximal susceptibility $\rho_c$, pooled over 100
    networks. The solid lines are a discrete lognormal fitted by maximum likelihood to $k \ge 1$ (for trained networks, Kolmogorov–Smirnov distance $D = 0.003$) and the binomial distribution expected at the densities $\rho_c$ of the realizations, with no fitted parameter (for random networks, $D = 0.002$).. The fraction of isolated nodes is $P(0) = 0.88$ (trained) and
    $0.38$ (random), and the mean degree is $\langle k \rangle = 0.22$
    (trained) and $1.03$ (random).
    (d)~Number of edges $\Delta L$ added between $\rho_c$ and the density
    $\rho_{90\%}$ at which the pruned MLP reaches $90\%$ test accuracy on
    MNIST without retraining, against the width $n$, for trained percolation.
    Each point is the mean over 40 networks of one architecture. Marker shapes
    indicate depth: $m = 2$ (circles), $4$ (squares), and $8$ (diamonds);
    colors indicate the width $n$ (color bar). Lines are power-law fits
    $\Delta L = a n^{\zeta}$ through the means of each depth, with
    $a = 18$, $\zeta = 0.814$ for $m = 2$;
    $a = 12$, $\zeta = 1.21$ for $m = 4$; and
    $a = 2.9$, $\zeta = 1.88$ for $m = 8$.%
  } 
  \label{fig:mlp}
\end{figure*}

Results indicate that in trained MLPs the largest connected component emerges earlier and grows more gradually than in untrained random networks.
Similarly, transversal paths emerge at much lower density and their number is in general higher than in random counterparts, thus providing more robust routes for information flow (\textbf{Fig.~\ref{fig:mlp}b}).

The early appearance of such connectivity structures in trained MLPs is associated with a broader node degree distribution $P(k)$ compared to untrained random networks.
At the density threshold, $P(k)$ tends to a binomial distribution for random MLPs,
while it approximates a discrete lognormal distribution
 for trained MLPs (\textbf{Fig.~\ref{fig:mlp}c}, \textbf{Text \ref{app:width_degree}}).
Similar to random networks (\textbf{Fig.~\ref{fig:crossings}b}, \textbf{Eq.~\eqref{eq:pc_fixed_m}}),
the density threshold for the emergence of the largest component in trained MLPs mostly depends on the network width and decays as a power law $\rho_c \propto  n^{-\gamma}$. Yet, the decay in trained MLPs is faster than in random networks as indicated by the larger scaling exponents (i.e. $\gamma \sim 1.6$, \textbf{Fig.~\ref{fig:depth}}, \textbf{Text \ref{app:threshold_scaling}}). 

Eventually, we find that the emergence of the largest connected component predicts the network sparsity required to reach the early learning phase ($90\%$ accuracy). Specifically, the number of edges separating the emergence of structure from the future learning grows with the network width as $\Delta L \propto n^{\zeta}$ and increases faster with its depth $m$ (\textbf{Fig.~\ref{fig:mlp}d}). This relation links network structure to performance and provides a practical criterion for determining effective sparsity without exhaustively exploring the full density range.
\subsection*{Emergence of performance in generative network models}
If successful training induces heterogeneous connectivity in ANNs, a natural question is whether such heterogeneity can \textit{per se} ease performance.
To address this question, we adopt a generative modeling approach where the networks are grown following edge preferential attachment rules. 
By reinforcing specific topological patterns preferential attachment is a natural candidate to generate heterogeneous connectivity structures \cite{Krapivsky2000}.
Here, we implement preferential rules that iteratively add weighted connections to stochastically reinforce either the presence of hubs or input-output paths in the network.

\begin{figure*}[h]
  \centering
  \includegraphics[width=\textwidth]{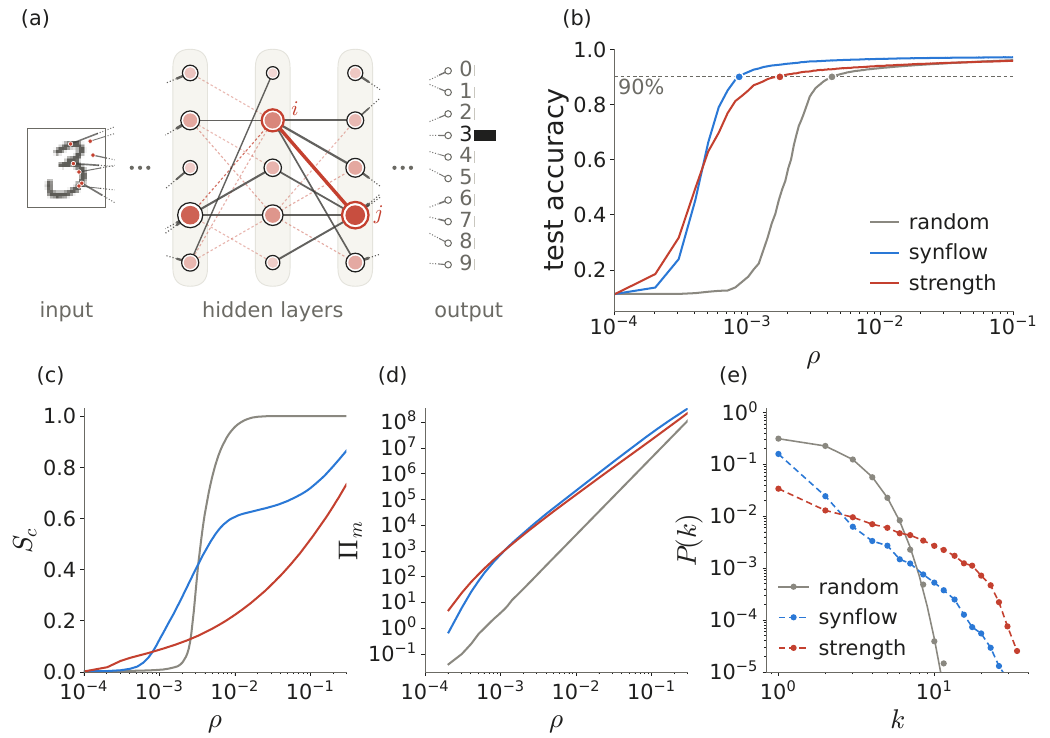}
  \caption{(a) Growth rule [Eq.~\eqref{eq:growth_kernel}]. A new edge (red) between nodes $i$ and $j$ of adjacent hidden layers is added with a probability proportional to the product of their scores: the node strengths for strength-based preferential attachment, or the SynFlow scores. Solid lines are existing edges, with widths proportional to the weight magnitudes, and dashed lines are admissible pairs.
  (b) Test accuracy on MNIST as a function of the density $\rho$ for networks grown by strength-based preferential attachment (strength, red), by SynFlow (blue), and at random (gray). The network has $m = 4$ hidden layers of $256$ nodes. The input and output layers stay fully connected to the first and last hidden layers. Only the edges between hidden layers are grown, and $\rho$ is the fraction of the $3 \times 256^2$ possible hidden-to-hidden edges that are present. Dashed horizontal line marks $90\%$ accuracy. Lines show the mean over 100 realizations. The densities at which each accuracy level is reached are given in Table~\ref{tab:S_thresholds} of the Supplementary Material.
  (c) Fraction $S_c$ of the $4 \times 256$ hidden nodes in the largest connected component, with edges taken as undirected, as a function of $\rho$.
  ((d) Number $\Pi_m$ of directed paths from the first to the last of the $m = 4$ hidden layers, as a function of $\rho$. The mean is taken over all realizations, those without any path counting as zero.
  (e) Degree distribution $P(k)$, where $k$ is the number of hidden-to-hidden edges of a hidden node. Each realization is taken at its own density $\rho_{90\%}$, the density at which it reaches $90\%$ test accuracy; $\rho_{90\%} = (4.0 \pm 0.7)\times10^{-3}$, $(8.3 \pm 1.6)\times10^{-4}$ and $(1.5 \pm 0.4)\times10^{-3}$ for random, SynFlow and strength (mean $\pm$ standard deviation over realizations). The degrees of all realizations are pooled ($100 \times 1024$ nodes) into logarithmic bins. $P(k)$ is the fraction of all hidden nodes per unit degree, so the isolated nodes are counted in the normalization: $P(0) = 0.24$, $0.80$ and $0.89$ for random, SynFlow and strength. The solid line is the binomial distribution expected for random growth at the densities $\rho_{90\%}$ of the realizations (Kolmogorov--Smirnov distance $D = 0.001$). Dashed lines simply connect the points of SynFlow and strength.
  }
  \label{fig:results}
\end{figure*}

Specifically, we consider a node strength-based preferential attachment \cite{Barrat2004} and a weighted path-based attachment comparable to the recent SynFlow-based method~\cite{Yao2025}
(\textbf{Fig.~\ref{fig:results}a}).
Thus, the probability that a new edge is created between node $i$ and $j$ in different adjacent layers is respectively proportional to

\begin{equation}
  p_{ij} \propto 
  \begin{cases}
    \bigl( s_i + \delta \bigr) \bigl( s_j+ \delta \bigr)
 \\
 \\
    \lvert w_{ij} \rvert \, \bigl( \phi_i + \delta \bigr) \bigl( \psi_j + \delta \bigr)

  \end{cases}
  \label{eq:growth_kernel}
\end{equation}

where $s_i = \sum_{k} \bigl( \lvert w_{ik}\rvert + \lvert w_{ki} \rvert \bigr)$ is the strength of node $i$, the sum of the absolute birth weights of its edges to the adjacent hidden layers, the fixed input and output edges being excluded.
For path-based attachment, $\phi_i$ measures how strongly node $i$ is reachable from the first hidden layer by summing the products of the absolute weights along all paths leading to $i$. Symmetrically, $\psi_j$ measures how strongly node $j$ can reach the last hidden layer. $\phi_i$ and $\psi_j$ are set to one for the first and last hidden-layer nodes respectively. Here $w_{ij}$ is the birth weight of the candidate edge, defined below.
The offset $\delta > 0$ keeps nodes with zero strength or synaptic flow eligible for selection \cite{Dorogovtsev2000PRL}. We set $\delta = 0.01$ for both methods, as this value best preserves accuracy while keeping the network as sparse as possible (\textbf{Text~\ref{app:delta}, Figs.~\ref{fig:S_delta_pas}, \ref{fig:S_delta_synflow}}).

Networks are generated from a layered graph corresponding to an MLP with an input layer of $784$ pixels, $m = 4$ hidden layers of $n = 256$ nodes, and an output layer of $10$ classes. As previously, 
the input and output layers are fully connected.
For the hidden layers, we implement a linear growth model where $l = 20$ new edges per step are added to the network following one of the above-mentioned preferential attachment rules (\textbf{Eq. \eqref{eq:growth_kernel}}). 
Each new edge receives a \textit{birth} weight $w_{ij}$ drawn from a uniform distribution whose variance depends on the current in-degree of node $j$ \cite{evci2022gradient}. The related biases are generated once regardless of the density (\textbf{Text \ref{app:growth_birth}}). 
We train the resulting network on MNIST using $10$ epochs with stochastic gradient descent, at each growth step up to a density $\rho = 0.3$. Both edge weights and biases are reset to their birth values at all steps. 

Results show that the network heterogeneity induced by the preferential attachment laws during the growing process allows the network to reach learning phases at lower connection density compared to random counterparts. Notably, path-based attachment enables the network to learn with the lowest number of connections, followed by strength-based and random growing (\textbf{Fig.~\ref{fig:results}b}).
This advantage depends neither on the total connectedness of the input and output layers (\textbf{Text \ref{app:full_networks}}) nor on the specific layer-wise density profile \cite{Frankle2021}, but reflects the specific distribution of the edges across the entire network (\textbf{Fig.~\ref{fig:S_null}}).
The resulting structural profiles, including node degree distributions (\textbf{Fig.~\ref{fig:results}c,d,e}), closely resemble those observed under correlated percolation of fully-trained MLPs (\textbf{Fig.~\ref{fig:mlp}a-c}).

The early performance advantage of path-based attachment can be directly attributed to the larger number of transversal paths it creates (\textbf{Fig.~\ref{fig:results}b,d}). 
Strengthening information flow between the input and output layers is directly linked to network function, but designing for it is computationally costly, since it requires global information. 
Strength-based rules, by contrast, use only local information and, by promoting hubs, provide a cheaper alternative to early learning at still reasonable sparsity levels.

\subsection*{Concluding remarks}

Viewing ANNs through the lens of network science, and not just as a collection of parameters, reveals the structural principles that govern their function and paves the way to principled constructions rather than trial and error designs.
In this work, we adopted a percolation perspective to investigate how connectivity structure relates to function in layered artificial neural networks.
Our main findings point to a two-way relationship between structure and function. Learning shapes structural heterogeneity, and such heterogeneity in turn enables efficient learning at sparser connectivity levels. 
From this perspective, the sparse subnetworks revealed by pruning are not merely a by-product of optimization, but can be seen as instances of a broader class of heterogeneous architectures that can be generated directly.

Our analysis focused on fully connected feed-forward architectures trained on MNIST, and on undirected representations of the weighted graphs. Extending the framework to other architectures and tasks, where sparse trainable subnetworks have also been identified \cite{Frankle2019}, and to directed percolation processes \cite{Dorogovtsev2001} will be necessary to assess the generality of our results. On the theoretical side, an analytical treatment of correlated percolation in trained networks, and of the scaling exponents observed here, remains an open challenge, possibly informed by the heavy-tailed properties of trained weights \cite{Martin2021}. Finally, coupling the growth rules more tightly with training dynamics \cite{Evci2020} could pave the way toward sparse-by-design learning schemes, and strengthen the bridge with network neuroscience, where generative models show how heterogeneous connectivity emerges from simple wiring rules \cite{Akarca2021,Fallani,nicosia}. 

We hope this work will encourage further studies of ANNs through the lens of network science. The heterogeneous structures that emerge with learning, and that alone can support function, reveal organizing principles that go beyond the individual parameters. 
We expect such heterogeneity to be a widespread feature of learning systems, artificial and biological alike, with important consequences for how they can be designed.

\section*{Acknowledgments}
This study was supported by the European Research Council
(ERC) under the European Union’s Horizon 2020 research and innovation program
(Grant Agreement N° 864729); 
by the
Agence Nationale de la Recherche under the France 2030 program (Grant Agreement
ANR-23-IACL-0008).
The content is solely the responsibility of the authors and does not necessarily represent the
official views of any of the funding agencies.

\nolinenumbers

\par\null

\clearpage
\bibliographystyle{plos2015}
\nolinenumbers
\begin{small}
\bibliography{converted_to_latex.bib}
\end{small}

\newpage

\subsection*{Figures}

\newpage

\end{document}


\renewcommand{\theequation}{S\arabic{equation}}
\renewcommand{\thefigure}{S\arabic{figure}}
\renewcommand{\thetable}{S\arabic{table}}
\renewcommand{\thesection}{S\Roman{section}}

\renewcommand{\theHequation}{S\arabic{equation}}
\renewcommand{\theHfigure}{S\arabic{figure}}
\renewcommand{\theHtable}{S\arabic{table}}
\vspace*{0.2in}

\begin{flushleft}
\section*{Supplementary Information}

\end{flushleft}



\section{Derivation of the percolation threshold}
\label{app:threshold}

We derive Eq.~\eqref{eq:pc_fixed_m} of the main text for the layered graph
$G$ with $m$ layers $\alpha = 1, \dots, m$ of $n$ nodes each, in which each
edge between adjacent layers is retained independently with probability $p$.
We take the limit $n \to \infty$ with $m$ and $pn$ fixed. The retained graph
is then a sparse inhomogeneous random graph with a finite number of types,
each layer being a type~\cite{soderberg2002, bollobas2007}. We apply the
results of Ref.~\cite{bollobas2007} to this case.

Let $B_{\alpha\beta}$ be the mean number of neighbors in layer $\beta$ of a
node of layer $\alpha$. Then $B = pn\,P$, where $P$ is the adjacency matrix
of a path graph on $m$ nodes. Nodes of the first and last layers thus have
mean degree $pn$ and nodes of the other layers $2pn$. In this limit, the
neighborhood of a node is described by a multitype branching process, in
which a node of layer $\alpha$ has a Poisson number of neighbors in layer
$\beta$, of mean $B_{\alpha\beta}$~\cite[Sec.~2.1]{bollobas2007}. The matrix
$B$ is irreducible, since the path graph is connected. The other conditions
of Ref.~\cite{bollobas2007} hold for any finite number of
types~\cite[Remark~4.5]{bollobas2007}.

Theorem~3.1 of Ref.~\cite{bollobas2007} then states that a giant component
exists if and only if the norm of the operator associated with $B$ exceeds
one. Since all layers have the same size, this operator is the symmetric
matrix $B$ itself, and its norm is the largest eigenvalue of $B$.

As $B$ is $pn$ times the adjacency matrix of a path with $m$ nodes, its
eigenvalues are~\cite[Sec.~1.4.4]{brouwer2012spectra}
\begin{equation}
  2pn\cos\!\left(\frac{r\pi}{m+1}\right) ,
  \qquad r = 1, \dots, m ,
  \label{eq:path_spectrum}
\end{equation}
with eigenvectors of components $\sin[r\pi\alpha/(m+1)]$. The largest
eigenvalue corresponds to $r = 1$, and setting it equal to one gives
Eq.~\eqref{eq:pc_fixed_m}.

The threshold $p_c$ decreases with the depth, from $p_c = 1/n$ for $m = 2$,
the threshold of the random bipartite graph (Sec.~\ref{app:crossings}), to
$p_c \simeq 1/(2n)$ for large $m$.

\section{Numerical methods for random layered networks}
\label{app:numerics}

\paragraph*{Sampling.}

We consider a layered graph with $m$ layers of width $n$, which has $L = (m-1)n^2$ potential edges.
The Newman--Ziff algorithm~\cite{newman2001} adds these edges one at a time, in a random order, and records an observable $Q$, for instance the size $S_1$ of the largest component, after each addition.
Bernoulli percolation with edge probability $p$ is then obtained without further simulation: the number of retained edges follows a binomial distribution, and the average of $Q$ at $p$ is the average of the recorded values weighted by this distribution.
For the largest graphs considered here, the list of potential edges cannot be stored, so that a random order of the edges cannot be drawn.
We therefore modify one step of the algorithm: at each step, we draw an edge uniformly among the $L$ potential edges, independently of the previous draws.
The same edge can thus be drawn twice, in which case the graph is unchanged. The graph obtained after $t$ draws no longer has exactly $t$ edges, and the binomial weights no longer apply. They are replaced by Poisson weights. Indeed Bernoulli percolation with parameter  $p = 1 - e^{-\lambda/L}$ is equivalent to having a number of independent draws with replacement itself given by a Poisson variable of mean $\lambda$.
The average of $Q$ at edge probability $p$ is therefore
\begin{equation}
  Q(p) = \sum_{t \geq 0} e^{-\lambda}\, \frac{\lambda^t}{t!}\, Q_t ,
  \qquad
  \lambda = -L \ln(1 - p) ,
  \label{eq:poisson}
\end{equation}
where $Q_t$ is the value of $Q$ after $t$ draws. Weights smaller than $10^{-14}$ times the largest one are neglected.
As in the original algorithm, a single sequence of draws gives $Q(p)$ for all values of $p$. Neither the edges nor the sequence $Q_t$ need to be stored, so that the memory grows only with the number of nodes.

We validated the sampler against the original algorithm at width $n = 2^{10}$ for every depth used here, $m = 2$, $4$, $8$, $16$, and $128$, with $3000$ realizations of each sampler and edge probabilities from $p = 0.9/(2n)$ to $p = 2.2/(2n)$, a range that contains the threshold $p_c = 1/[2n\cos(\pi/(m+1))]$ for every $m$. For every observable used here, including $S_1$ and $S_2/S_1$, the two samplers agree within $2.9$ standard errors at every value of $p$.

\paragraph*{Grid, realizations, and errors.}
For each $(n, m)$, the ratio
\begin{equation}
    R_n = \langle S_2 \rangle / \langle S_1 \rangle
    \label{eq:ratio}
\end{equation}
is evaluated on a uniform grid of mean degrees $\langle k \rangle$, from $0.9\,(m-1)/m$ to $1.2\,\langle k \rangle_c$, the same range for every $n$. The grid step is chosen as half the standard deviation of the Poisson weights of Eq.~\eqref{eq:poisson} at the lower end of the grid for $n = 2^{10}$. Since this standard deviation decreases as $n^{-1/2}$, the step is halved at every second doubling of $n$.
The grid for width $n$ is thus contained in that for width $2n$, and $R_n$ and $R_{2n}$ are compared at identical values of $\langle k \rangle$, without interpolation between grids.
We generate $20\,000$ realizations for $n \leq 2^{16}$ and $4\,000$ for $n > 2^{16}$, each from an independent random stream, and split them into $50$ blocks.
Statistical errors are delete-one-block jackknife estimates: $R(n)$ is recomputed $50$ times, each time without one block, and its variance is estimated from the spread of these $50$ values.
A crossing of $R_n$ and $R_{2n}$ depends on two independent sets of realizations so their variance adds.

\paragraph*{Locating the crossings.}
Below the threshold, $R_{2n} > R_n$; above it, $R_{2n} < R_n$. We locate the crossing $R_{2n}(\langle k \rangle) = R_n(\langle k \rangle)$ at the sign change of $R_n - R_{2n}$ from negative to positive, by linear interpolation between the two adjacent grid points.
Doubling the grid step changes every crossing by less than $0.1$ standard errors, so that the error due to the linear interpolation is negligible.

When $R_n - R_{2n}$ changes sign from negative to positive more than once, we keep the crossing closest to the mean degree at which $R_{2n}$ decreases most steeply. This happens for two pairs of widths. For $m = 2$ and $n = 2^{21}$, $2^{22}$, four additional crossings lie at $\langle k \rangle < 0.68\, \langle k \rangle_c$, where both ratios are close to $0.9$ and differ by less than $10^{-3}$, so that the sign of their difference is set by statistical noise. For $m = 128$ and $n = 2^{16}$, $2^{17}$, two crossings lie close to each other.

\section{Crossings for all depths and comparison with the leading-order threshold}
\label{app:crossings}

\begin{figure}[h]
  \centering
  \includegraphics[width=\textwidth]{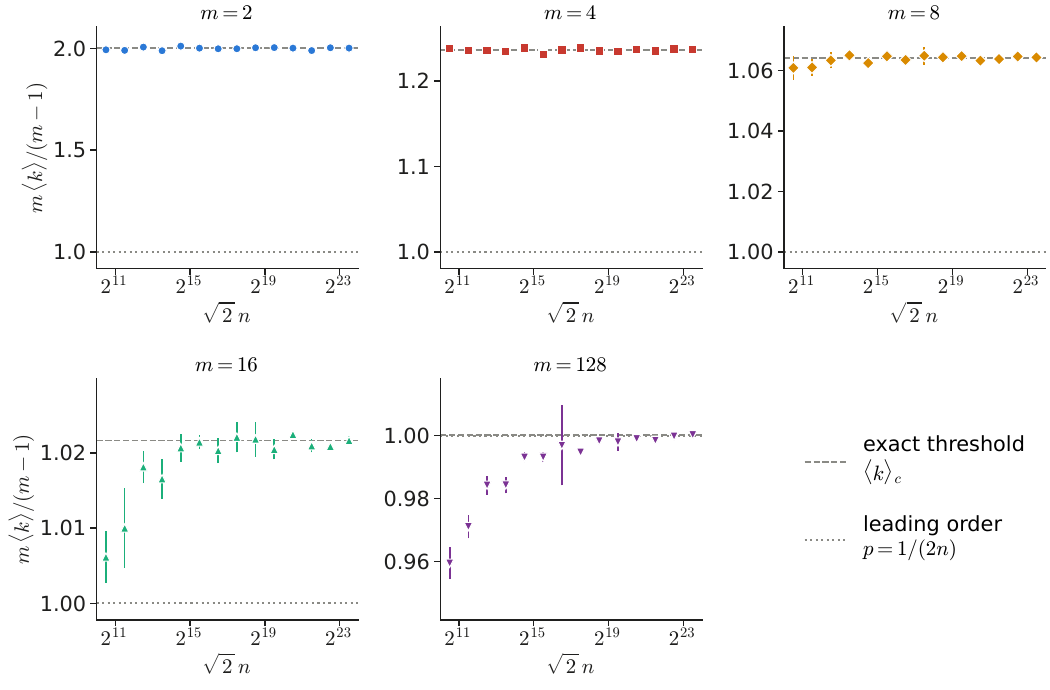}
  \caption{Crossings of $R_n$ and $R_{2n}$ for $m = 2$, $4$, $8$, $16$ and $128$ layers, multiplied by $m/(m-1)$, i.e., divided by the mean degree at the leading-order threshold $p = 1/(2n)$, and plotted against the geometric mean $\sqrt{2}\,n$ of the two widths. Dashed lines: exact threshold, at which this quantity equals $1/\cos[\pi/(m+1)]$ [Eq.~\eqref{eq:pc_fixed_m}]. Dotted lines: leading order, $1$. Note the different vertical scales. Error bars are jackknife estimates of the standard error.}
  \label{fig:S_crossings}
\end{figure}

Following the notations of the main text, $\langle k \rangle_c = (m-1)/(m\cos[\pi/(m+1)])$ is the critical mean degree. 
To leading order in the depth, the threshold is $p = 1/(2n)$, which corresponds to the mean degree $(m-1)/m$ for every $n$. Figure~\ref{fig:S_crossings} therefore shows the crossings multiplied by $m/(m-1)$, for $m \in \{2, 4,8,16,128\}$. We compare the leading-order prediction with the exact threshold [Eq.~\eqref{eq:pc_fixed_m}].

For $m = 2$, the layered graph is the random bipartite graph with two parts of $n$ nodes, in which each of the $n^2$ pairs of nodes from different parts is an edge with probability $p$. Its threshold is $p_c = 1/n$, a textbook result~\cite{NewmanStrogatzWatts2001, Do2023}, which coincides with Eq.~\eqref{eq:pc_fixed_m} for $m = 2$.

\begin{figure}[h]
  \centering
  \includegraphics[width=\textwidth]{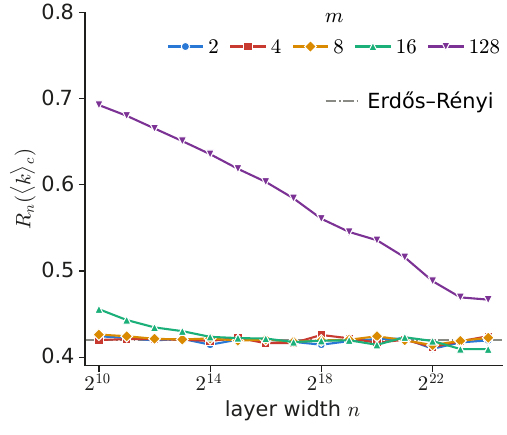}
  \caption{Ratio $R_n = \langle S_2 \rangle / \langle S_1 \rangle$ at the critical mean degree $\langle k \rangle_c$ for $m = 2$, $4$, $8$, $16$, and $128$ layers, as a function of the width $n$.  Dash-dotted line: value of $\langle S_2 \rangle / \langle S_1 \rangle$ for the Erd\H{o}s--R\'enyi graph at its threshold, approximately $0.42$.}
  \label{fig:S_ratio_kc}
\end{figure}

Figure~\ref{fig:S_ratio_kc} shows the ratio $R_n = \langle S_2 \rangle / \langle S_1 \rangle$ of the mean sizes of the second and first largest components, evaluated at the exact threshold mean degree $\langle k \rangle_c$, as a function of the layer width $n$ for depths $m = 2$, $4$, $8$, $16$ and $128$.
For $m = 2$, $4$ and $8$, $R_n(\langle k \rangle_c)$ is nearly independent of $n$, between $0.41$ and $0.43$, as expected if the first and second largest components obey the same finite-size scaling.
For $m = 16$, $R_n(\langle k \rangle_c)$ decreases from $0.46$ at $n = 2^{10}$ to $0.42$ at $n \approx 2^{15}$ and then fluctuates around this value.
For $m = 128$, it decreases from $0.69$ to $0.47$ over the whole range $n = 2^{10}$--$2^{24}$ and has not yet converged.

The common value $R_n(\langle k \rangle_c) \approx 0.42$ coincides with that of the Erd\H{o}s--R\'enyi random graph $G(N, p)$ with $N$ nodes at its threshold $p = 1/N$: simulating this graph for $N = 2^{14}$ to $2^{20}$, we obtain $\langle S_2 \rangle / \langle S_1 \rangle$ between $0.415$ and $0.421$, with statistical errors from $0.002$ to $0.007$.
This agreement is expected if layered graphs of fixed depth $m$ belong to the mean-field universality class of the Erd\H{o}s--R\'enyi graph. 


\section{Correlated percolation in MLPs of other widths and depths}
\label{app:widths}

\paragraph*{Training.}
\label{app:width_training}
The MLPs have an input layer of $784$ pixels, $m \in \{2, 4, 8\}$ hidden layers of width
$n$, and an output layer of $10$ classes, with ReLU activations and without dropout or
normalization layers. The widths are spaced evenly in $\log n$, $n = 2^{5 + k/4}$ rounded
to the closest integer for $k = 0, \dots, 24$, i.e. $25$ widths from $n = 32$ to
$n = 2048$. The weights and biases are initialized with the default initialization of
PyTorch. Each network is trained on the $60\,000$ training images of MNIST, with
normalized inputs and no data augmentation, for $40$ epochs of stochastic gradient descent
(learning rate $0.1$, batch size $128$, no momentum, no weight decay, no early stopping).
We train $40$ networks per $(m, n)$, $3000$ in total, from independent random initializations and orders of the training data, and $60$ more for $(m, n) = (4, 256)$, which thus has $100$. Eight networks, all with $m = 8$ hidden layers ($n = 45$, $152$, $256$, $724$ twice, $861$, $1218$ and $2048$), did not train: seven stayed at chance level ($9.8\%$ test accuracy) and one reached $48\%$. They are excluded, because a network that has not learned keeps weights close to their random initialization. Every other network exceeds $95\%$ test accuracy on the $10\,000$ test images; the mean per $(m, n)$ rises with $n$, from $96.4$--$96.9\%$ at
$n = 32$ to $98.3$--$98.4\%$ at $n = 2048$, and depth lowers it only at small $n$.

\paragraph*{Observables.}
\label{app:width_observables}
As in the main text, $N = mn$ is the number of hidden nodes, $L = (m-1)n^2$ the number of
edges between hidden layers, $\rho$ the fraction of these edges that are retained,
$S_c$ the relative size of the largest component, the susceptibility
\begin{equation}
    \chi = \frac{\sum_{S \neq S_1} |S|^2}{\sum_{S \neq S_1} |S|},
    \label{eq:chi}
\end{equation}
where $S_i$ is the size of the $i$-th largest component,
and $\Pi_{m}$ the number of directed paths from the first to the last hidden layer. With $A^{(\alpha)} \in \{0,1\}^{n \times n}$ the matrix of retained edges from hidden layer $\alpha$
to hidden layer $\alpha+1$, this number is
\begin{equation}
    \Pi_{m} = \mathbf{1}^{\mathsf{T}} A^{(1)} A^{(2)} \cdots A^{(m-1)} \, \mathbf{1},
    \label{eq:paths}
\end{equation}
where $\mathbf{1}$ is the vector of ones of length $n$. We evaluate it from right to left
as $m-1$ matrix--vector products, at a cost proportional to the number of edges $L$ for
each density.
For each network, $\rho_c$ is identified as the density at which $\chi$ is maximal, and
$\chi_{\max}$ the value of this maximum.
The accuracy of the pruned network is computed on the test set at each density, after
pruning only the weights between hidden layers; the input and output weights and all
biases are kept as trained, and the network is not retrained. The density $\rho_{90\%}$
at which the accuracy first reaches $90\%$ is interpolated between the two recorded
densities around it. Since these densities are spaced uniformly on a logarithmic scale,
the interpolation is linear in $\ln \rho$.

\begin{figure}[h]
  \centering
  \includegraphics[width=\textwidth]{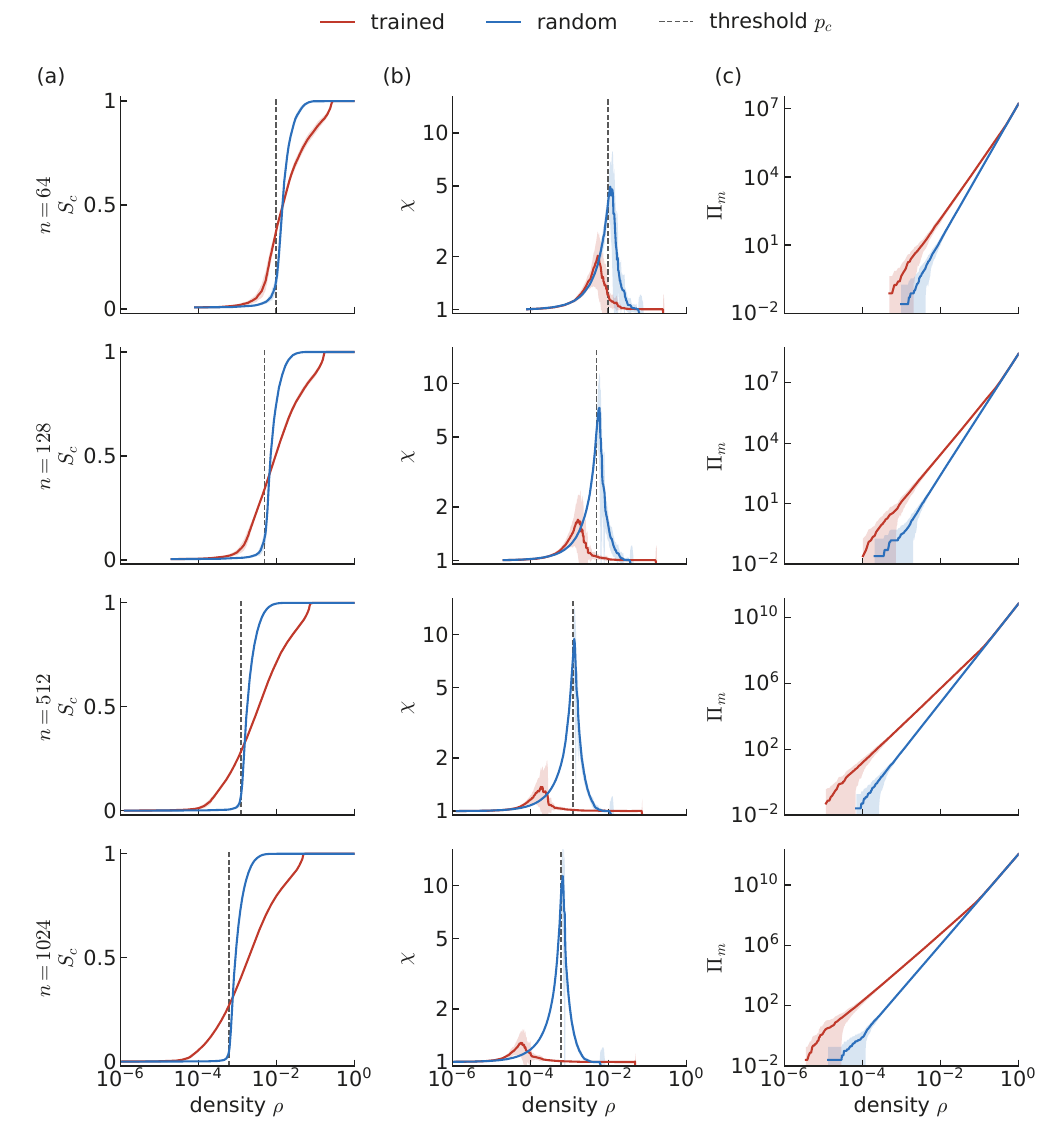}
  \caption{Correlated percolation, with edges retained by decreasing magnitude of their trained weight (trained, red), and random percolation (random, blue) of MLPs with $m = 4$ hidden layers of width $n = 64$, $128$, $512$, and $1024$ (rows), as a function of the density $\rho$ of retained edges between hidden layers. (a) Relative size $S_c$ of the largest component. (b) Susceptibility $\chi$ [Eq.~\eqref{eq:chi}]. (c) Number $\Pi_{m}$ of directed paths from the first to the last hidden layer [Eq.~\eqref{eq:paths}], averaged over all networks, including those without any path. Dashed lines mark the Bernoulli threshold $p_c$ [Eq.~\eqref{eq:pc_fixed_m}]. Lines show means over $40$ networks, and shaded areas one standard deviation. The case $n = 256$ is shown in Fig.~\ref{fig:mlp}.}
  \label{fig:S_widths}
\end{figure}

\paragraph*{Results.}
\label{app:width_results}
The scaling analysis of Sec.~\ref{app:threshold_scaling} uses $\rho_c$ of every network. The pruned accuracy is computed for every network, and $\rho_{90\%}$ enters Fig.~\ref{fig:mlp}(d) for all depths $m \in \{2, 4, 8\}$ and all $25$ widths $n$. The curves of $S_c$, $\chi$ and $\Pi_m$ are shown for $m = 4$ and $n \in \{64, 128, 256, 512, 1024\}$ (Figs.~\ref{fig:mlp} and \ref{fig:S_widths}).
For these five widths the mean test accuracy ranges from $97.85 \pm 0.09\%$ for $n = 64$ to
$98.35 \pm 0.07\%$ for $n = 1024$.
Table~\ref{tab:S_widths} gives the characteristic densities, and Table~\ref{tab:S_ratios}
their ratios between random and correlated percolation.
For random percolation, $\chi_{\max}$ increases overall with $n$, from $7.5$ to $16.9$, and
$\rho_c$ lies $7$--$24\%$ above the threshold $p_c$ [Eq.~\eqref{eq:pc_fixed_m}].
For correlated percolation, $\chi_{\max}$ decreases with $n$, from $2.6$ to $1.5$, and the
largest component holds a fraction of the nodes at $\rho_c$ that decreases from $15\%$
to $2.0\%$.

Both the advantage of correlated percolation at low density and its disadvantage at
$S_c = 0.9$ increase with $n$.

\begin{table}[h]
  \centering
  \caption{Characteristic densities of correlated (C) and random (R) percolation in MLPs with $m = 4$ hidden layers of width $n$: Bernoulli threshold $p_c$ [Eq.~\eqref{eq:pc_fixed_m}]; density $\rho_c$ and height $\chi_{\max}$ of the susceptibility peak, and relative size $S_c$ of the largest component at $\rho_c$; density $\rho_{90\%}$ at which the pruned network reaches $90\%$ test accuracy. Every quantity is computed for each network and given as mean $\pm$ standard deviation over $40$ networks.}
  \label{tab:S_widths}
  \begin{tabular}{r c c c c c c}
    \hline\hline
    $n$ & $p_c\ (10^{-3})$ & & $\rho_c\ (10^{-3})$ & $\chi_{\max}$ & $S_c(\rho_c)$ & $\rho_{90\%}$ \\
    \hline
    64   & 9.66  & C & $6.1 \pm 1.9$     & $2.6 \pm 0.8$  & $0.15 \pm 0.09$   & $0.169 \pm 0.035$ \\
         &       & R & $12.0 \pm 1.8$    & $7.5 \pm 3.1$  & $0.26 \pm 0.12$   & $0.702 \pm 0.039$ \\[2pt]
    128  & 4.83  & C & $1.86 \pm 0.60$   & $2.3 \pm 1.0$  & $0.095 \pm 0.056$ & $0.088 \pm 0.019$ \\
         &       & R & $5.88 \pm 0.60$   & $10.7 \pm 4.8$ & $0.22 \pm 0.10$   & $0.509 \pm 0.044$ \\[2pt]
    256  & 2.41  & C & $0.58 \pm 0.18$   & $1.8 \pm 0.6$  & $0.053 \pm 0.030$ & $0.046 \pm 0.011$ \\
         &       & R & $2.69 \pm 0.25$   & $10.6 \pm 5.1$ & $0.14 \pm 0.07$   & $0.398 \pm 0.031$ \\[2pt]
    512  & 1.21  & C & $0.200 \pm 0.077$ & $1.7 \pm 0.7$  & $0.037 \pm 0.026$ & $0.028 \pm 0.009$ \\
         &       & R & $1.30 \pm 0.11$   & $12.7 \pm 6.9$ & $0.11 \pm 0.06$   & $0.336 \pm 0.042$ \\[2pt]
    1024 & 0.604 & C & $0.063 \pm 0.019$ & $1.5 \pm 0.3$  & $0.020 \pm 0.011$ & $0.0174 \pm 0.0042$ \\
         &       & R & $0.661 \pm 0.041$ & $16.9 \pm 9.6$ & $0.12 \pm 0.06$   & $0.309 \pm 0.035$ \\
    \hline\hline
  \end{tabular}
\end{table}

\begin{table}[h]
  \centering
  \small
  \setlength{\tabcolsep}{4pt}
  \caption{Ratios between the densities required by random and by correlated percolation in MLPs with $m = 4$ hidden layers of width $n$. A ratio above one means that correlated percolation requires fewer edges. Columns: position of the maximum of $\chi$, taken on the mean curve [as in Fig.~\ref{fig:mlp}(a)] and for each network [as in Fig.~\ref{fig:mlp}(d)]; densities at which the mean of $S_c$ reaches $0.01$ and $0.9$; density at which the mean of $\Pi_{m}$ reaches one; $\rho_{90\%}$ for each network. The last two columns give $\rho_{90\%}/\rho_c$ for each network, for correlated (C) and random (R) percolation. Ratios computed for each network compare the two orderings of the same trained weights and are given as mean $\pm$ standard deviation over $40$ networks; the other ratios are read on the mean curves, on the logarithmic grid of recorded densities.}
  \label{tab:S_ratios}
  \begin{tabular}{r cc cc c c cc}
    \hline\hline
    & \multicolumn{2}{c}{$\rho_c$} & \multicolumn{2}{c}{$S_c$} & & & \multicolumn{2}{c}{$\rho_{90\%}/\rho_c$} \\
    $n$ & curve & network & $0.01$ & $0.9$ & $\Pi_{m} = 1$ & $\rho_{90\%}$ & C & R \\
    \hline
    64   & 2.1  & $2.1 \pm 0.7$  & 2.0  & 0.21  & 3.2  & $4.3 \pm 1.0$  & $30 \pm 11$   & $60 \pm 11$  \\
    128  & 3.6  & $3.5 \pm 1.0$  & 4.5  & 0.14  & 4.9  & $6.1 \pm 1.7$  & $51 \pm 19$   & $88 \pm 12$  \\
    256  & 5.4  & $5.1 \pm 1.5$  & 7.0  & 0.11  & 5.6  & $9.1 \pm 2.2$  & $86 \pm 30$   & $149 \pm 17$ \\
    512  & 7.2  & $7.4 \pm 2.6$  & 9.1  & 0.083 & 7.8  & $12.9 \pm 3.4$ & $158 \pm 74$  & $261 \pm 43$ \\
    1024 & 11.9 & $11.4 \pm 3.5$ & 11.9 & 0.067 & 13.3 & $18.3 \pm 2.9$ & $301 \pm 130$ & $469 \pm 56$ \\
    \hline\hline
  \end{tabular}
\end{table}

\paragraph*{Degree distribution.}
\label{app:width_degree}
In Fig.~\ref{fig:mlp}(c), the degree $k$ of a hidden node counts its retained edges to
both adjacent hidden layers, and the distribution is pooled over the $100$ networks with
$m = 4$ and $n = 256$. Each network is taken at its own density $\rho_{c}$.

For correlated percolation, the line is a discrete lognormal distribution fitted by maximum
likelihood to the degrees $k \geq 1$~\cite{Clauset2009}: $P(k)$ is proportional to the
lognormal density evaluated at $k = 1, \dots, k_{\max}$, with $k_{\max}$ the largest
observed degree. For random percolation, the line is the binomial distribution expected at
the densities $\rho_c$ of the networks, which has no free parameter. The quality of each
curve is measured by the Kolmogorov--Smirnov distance $D$, the largest difference between
the empirical and the model cumulative distributions.

\begin{figure}[t]
 \centering
\includegraphics[width=\linewidth]{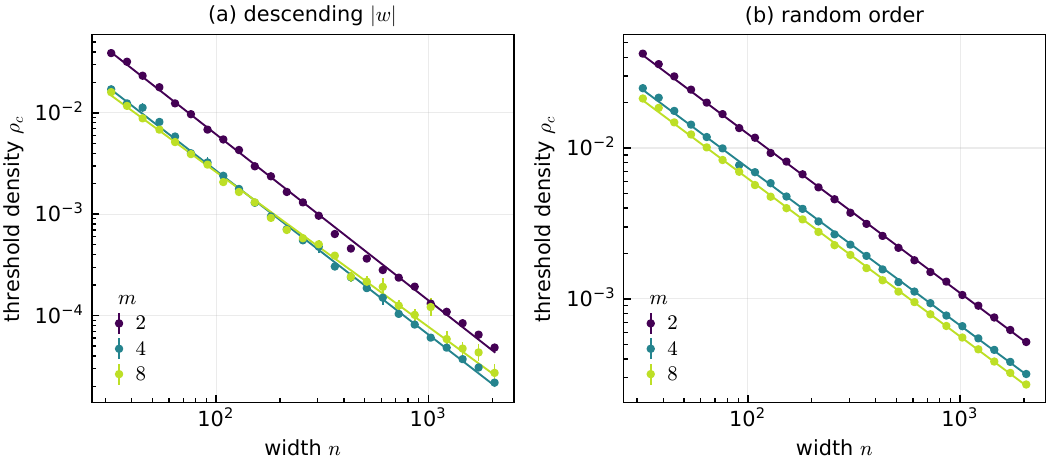}
\caption{Threshold density $\rho_c$ (fraction of the edges of the network at which the largest component emerges), estimated as the position of the maximum of the susceptibility $\chi$, against the layer width $n$, for MLPs with $m = 2$, $4$ and $8$ hidden layers.
    (a)~Edges added by decreasing magnitude $\lvert w \rvert$ of their trained weight $w$.
    (b)~Edges added in random order.
    Each point is the geometric mean of $\rho_c$ over the $40$ networks of one $(m, n)$, excluding networks that did not train (Sec.~\ref{app:width_training}).
    Error bars are one standard error of the mean of $\ln \rho_c$, including the spacing of the logarithmic grid on which $\chi$ is recorded.
    Lines are the power laws $\rho_c = A_m\, n^{-\gamma_m}$ of Eq.~\eqref{eq:depth_fit}, with prefactor $A_m$ and exponent $\gamma_m$ fitted separately for each depth $m$ over all $25$ widths; the fitted values are given in Sec.~\ref{app:threshold_scaling}.}
\label{fig:depth}
\end{figure}

\paragraph*{Scaling of the threshold density with width and depth}
\label{app:threshold_scaling}
We estimate the threshold density $\rho_c$ of an MLP with $m$ hidden layers of width $n$ (the fraction of its edges, added in a given order, at which the largest component emerges) by the position of the maximum of the susceptibility $\chi$. For each depth $m$ we fit, separately,
\begin{equation}
  \rho_c = A_m \, n^{-\gamma_m}
  \label{eq:depth_fit}
\end{equation}
with prefactor $A_m$ and exponent $\gamma_m$, over all $25$ widths, by weighted least squares on the mean of $\ln \rho_c$ over networks (Fig.~\ref{fig:depth}).
With edges added by decreasing magnitude $\lvert w \rvert$ of their trained weight $w$ (Fig.~\ref{fig:depth}a), $\rho_c$ decays much faster than $1/n$: $\gamma_2 = 1.638 \pm 0.007$, $\gamma_4 = 1.618 \pm 0.007$ and $\gamma_8 = 1.527 \pm 0.016$, with $A_2 = 11.56 \pm 0.46$, $A_4 = 4.62 \pm 0.19$ and $A_8 = 2.95 \pm 0.24$. The exponents for $m = 2$ and $m = 4$ are close (difference $0.020 \pm 0.010$); the one for $m = 8$ is smaller.
With edges added in random order (Fig.~\ref{fig:depth}b), $\gamma_m = 1.045$--$1.055$ at every depth, close to the exponent $1$ of the threshold $p_c \propto 1/n$ of the random layered graph [Eq.~\eqref{eq:pc_fixed_m}]; the small excess comes from the finite-size shift of the maximum of $\chi$ away from the threshold.

\section{Growth experiments: implementation details}
\label{app:growth}

\paragraph*{Architecture and density.}
\label{app:growth_architecture}
The network has $m=4$ hidden layers of $n = 256$ nodes; the input and output layers start fully connected.
We generate $100$ independent realizations for each method, and $20$ for each offset $\delta$ of Sec.~\ref{app:delta}.

\paragraph*{Training.}
\label{app:growth_training}
At each growth step, the sparse network is trained from its birth weights and initial biases, so that nothing is carried over from earlier steps. We use the $60\,000$ training images of MNIST, normalized with the mean $0.1307$ and standard deviation $0.3081$ of the training pixels, without data augmentation, and $10$ epochs of stochastic gradient descent on the cross-entropy loss (learning rate $0.01$, batch size $128$, no momentum, no weight decay). The input and output edges are trained together with the hidden-to-hidden edges, and absent edges stay at zero weight. The test accuracy is then measured on the $10\,000$ test images.
The order of the training images is drawn from one random-number stream per realization, with a new random permutation at every epoch; the stream continues from one growth step to the next.
Realization $i$ of every method, including random growth and the null models, has the same initial dense weights, biases and data stream, so that the methods are compared on paired realizations.

\paragraph*{Growth rules.}
Growth starts from empty hidden-to-hidden weight matrices, the input and output layers being fully connected. At each step, the candidates are all absent edges between adjacent hidden layers. Each candidate receives the score of Eq.~\eqref{eq:growth_kernel}; the scores are computed at the beginning of the step, normalized jointly over the $m-1$ weight matrices, and $l = 20$ edges are drawn without replacement with probabilities proportional to them. Since the normalization is joint, the number of edges that each matrix receives is not imposed but results from the rule (Sec.~\ref{app:structure}).
For strength preferential attachment, the strength $s_i$ of node $i$ is the sum of the absolute birth weights of its edges to the adjacent hidden layers; the input and output edges are not counted.
For random growth, the $l = 20$ edges are drawn uniformly among the same candidates, without offset $\delta$.
All scores read birth weights only, so training never changes which edges are added.

\paragraph*{Birth weights.}
\label{app:growth_birth}
In practice, the birth weight of the edge $(i, j)$ is obtained by rescaling the weight that the default initialization of PyTorch gives to this edge in the fully connected network. That weight is uniform in $[-1/\sqrt{k_j^{\mathrm{full}}},\, 1/\sqrt{k_j^{\mathrm{full}}}]$, where $k_j^{\mathrm{full}}$ is the in-degree of node $j$ in the fully connected network, i.e., the number of nodes in the layer of $i$. Multiplying it by $\sqrt{k_j^{\mathrm{full}}/(k_j + 1)}$, where $k_j$ is the in-degree of $j$ before the step, gives the uniform distribution in $[-1/\sqrt{k_j + 1},\, 1/\sqrt{k_j + 1}]$. When several edges enter $j$ during the same step, they all use the same $k_j$.
The biases are drawn once from the default initialization of PyTorch, uniform in $[-1/\sqrt{k_j^{\mathrm{full}}},\, 1/\sqrt{k_j^{\mathrm{full}}}]$ for node $j$. The fixed input and output edges keep the unscaled PyTorch default weights.


\section{Choice of the offset $\delta$ and accuracy thresholds}
\label{app:delta}

\begin{figure}[h]
  \centering
  \includegraphics[width=\textwidth]{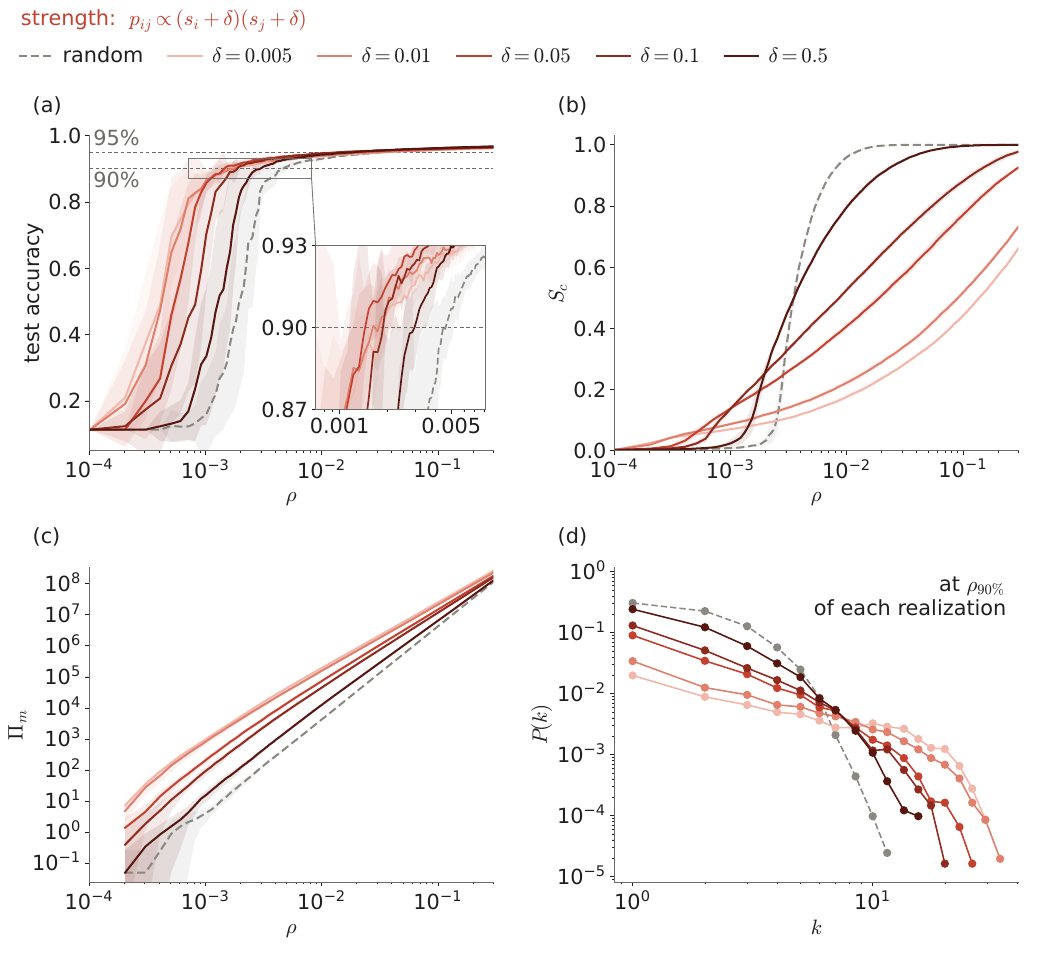}
  \caption{Networks grown by strength-based preferential attachment with offsets $\delta = 0.005$, $0.01$, $0.05$, $0.1$ and $0.5$ (light to dark red), compared with random growth (gray, dashed). The network has $m = 4$ hidden layers of $256$ nodes; the input and output layers are fully connected and fixed, and $\rho$ is the fraction of the $3 \times 256^2$ possible hidden-to-hidden edges that are present.
(a) Test accuracy on MNIST as a function of $\rho$; dashed horizontal lines mark $90\%$ and $95\%$ accuracy, and the inset zooms on the $90\%$ crossings.
(b) Fraction $S_c$ of the $4 \times 256$ hidden nodes in the largest connected component.
(c) Number $\Pi_m$ of directed paths from the first to the last hidden layer, averaged over all realizations, including those without any path.
(a)--(c): lines show means over $20$ realizations and shaded areas one standard deviation.
(d) Degree distribution $P(k)$, where $k$ is the number of hidden-to-hidden edges of a hidden node, each realization taken at its own density $\rho_{90\%}$, the density at which it reaches $90\%$ test accuracy; degrees of the $20$ realizations pooled into logarithmic bins, $P(k)$ being the fraction of all hidden nodes per unit degree.}
  \label{fig:S_delta_pas}
\end{figure}

\begin{figure}[h]
  \centering
  \includegraphics[width=\textwidth]{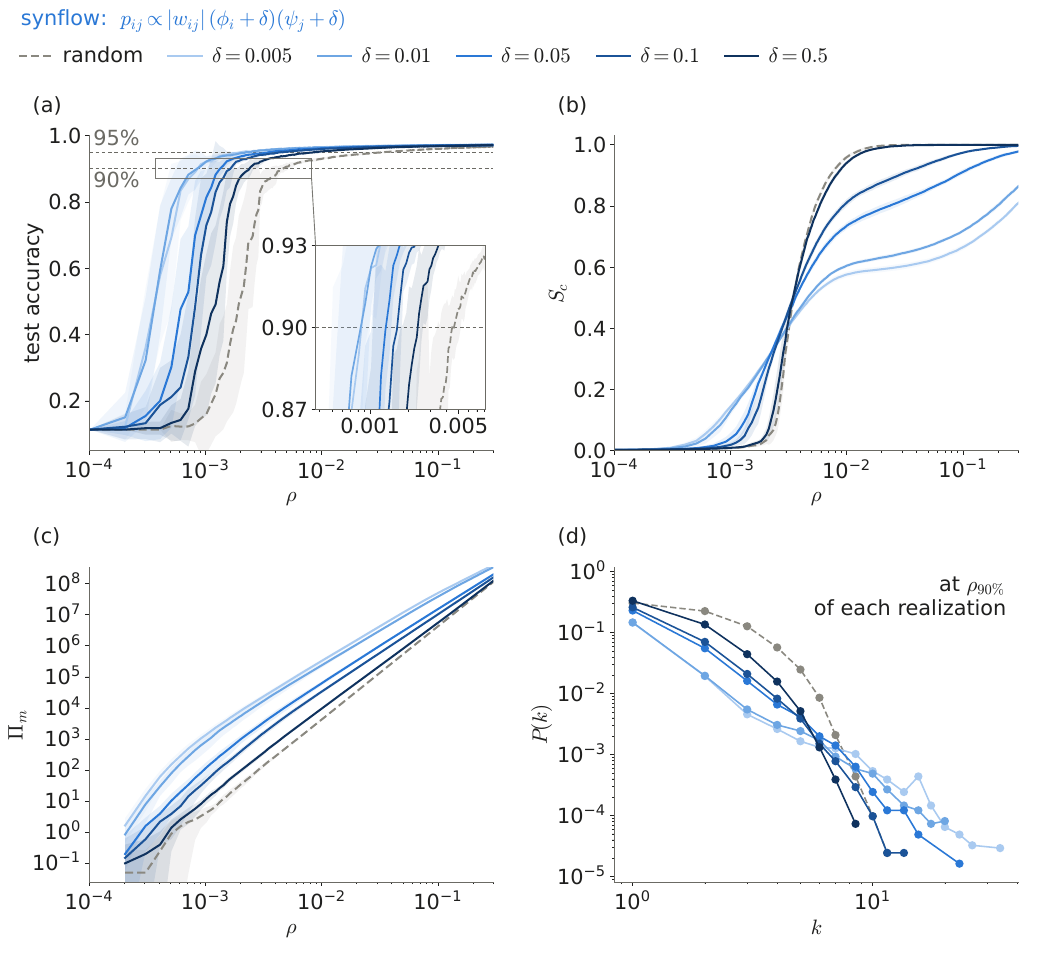}
  \caption{Networks grown by SynFlow with offsets $\delta = 0.005$, $0.01$, $0.05$, $0.1$ and $0.5$ (light to dark blue), compared with random growth (gray, dashed). The network has $m = 4$ hidden layers of $256$ nodes; the input and output layers are fully connected and fixed, and $\rho$ is the fraction of the $3 \times 256^2$ possible hidden-to-hidden edges that are present.
(a) Test accuracy on MNIST as a function of $\rho$; dashed horizontal lines mark $90\%$ and $95\%$ accuracy, and the inset zooms on the $90\%$ crossings.
(b) Fraction $S_c$ of the $4 \times 256$ hidden nodes in the largest connected component.
(c) Number $\Pi_m$ of directed paths from the first to the last hidden layer, averaged over all realizations, including those without any path.
(a)--(c): lines show means over $20$ realizations and shaded areas one standard deviation.
(d) Degree distribution $P(k)$, where $k$ is the number of hidden-to-hidden edges of a hidden node, each realization taken at its own density $\rho_{90\%}$, the density at which it reaches $90\%$ test accuracy; degrees of the $20$ realizations pooled into logarithmic bins, $P(k)$ being the fraction of all hidden nodes per unit degree.}
  \label{fig:S_delta_synflow}
\end{figure}

The offset $\delta$ enters both strength preferential attachment and SynFlow [Eq.~\eqref{eq:growth_kernel}]. It allows nodes without edges, or without paths from the first or to the last hidden layer, to be selected. As $\delta$ increases, strength preferential attachment approaches uniform random growth.
We grew networks with $\delta \in \{0.005,0.01, 0.05, 0.1, 0.5\}$ for both methods, $20$ realizations each (Fig.~\ref{fig:S_delta_pas}, Fig.~\ref{fig:S_delta_synflow} and Table~\ref{tab:S_thresholds}). For the chosen $\delta$, we then grew $100$ realizations for each method (Sec.~\ref{app:growth}).

We kept the offset with the lowest mean density $\rho_{90\%}$ at which the test accuracy reaches $90\%$, over the first $20$ realizations.
This gives $\delta = 0.01$ for both strength ($\rho_{90\%} = (1.42 \pm 0.41)\times10^{-3}$, with $\delta = 0.005$ and $0.05$ equivalent within one standard deviation) and SynFlow ($\rho_{90\%} = (7.4 \pm 1.4)\times10^{-4}$).
For larger offsets, $\rho_{90\%}$ increases with $\delta$, and every offset reaches $90\%$ before random growth ($\rho_{90\%} = (4.0 \pm 0.7)\times10^{-3}$).
Table~\ref{tab:S_thresholds} also gives the densities reached by the layer-shuffled null models (Sec.~\ref{app:growth_null}).

Performance and structural observables are given as a function of the density in Fig.~\ref{fig:S_delta_pas} for strength preferential attachment and in Fig.~\ref{fig:S_delta_synflow} for SynFlow. Increasing $\delta$ brings both the performance and the structural observables closer to those of random growth.

\begin{table}[h]
  \centering
  \caption{Hidden-to-hidden densities $\rho$, in units of $10^{-3}$, at which the test accuracy first reaches $20\%$, $50\%$, $80\%$, $90\%$ and $95\%$, for every growth method. The input and output layers are fully connected and fixed. Values are mean $\pm$ standard deviation of the per-realization values over 20 realizations, or 100 for the rows marked with an asterisk (those of Fig.~\ref{fig:results}). Densities are interpolated linearly in $\ln \rho$ between consecutive growth steps. Every realization reaches every level. At the end of the growth ($\rho = 0.3$) the mean test accuracy is between $0.963$ and $0.972$ for every method.}
  \label{tab:S_thresholds}
  \small
  \setlength{\tabcolsep}{4pt}
  \resizebox{\linewidth}{!}{%
  \begin{tabular}{l l c c c c c}
    \hline\hline
    method & $\delta$ & $20\%$ & $50\%$ & $80\%$ & $90\%$ & $95\%$ \\
    \hline
    Strength         & $0.005$ & $0.23 \pm 0.10$ & $0.38 \pm 0.11$ & $0.65 \pm 0.21$ & $1.57 \pm 0.33$ & $21 \pm 7$ \\
    Strength$^\ast$  & $0.01$  & $0.25 \pm 0.10$ & $0.43 \pm 0.15$ & $0.68 \pm 0.23$ & $1.48 \pm 0.44$ & $19 \pm 6$ \\
    Strength         & $0.05$  & $0.36 \pm 0.12$ & $0.54 \pm 0.13$ & $0.80 \pm 0.14$ & $1.43 \pm 0.30$ & $11 \pm 2$ \\
    Strength         & $0.1$   & $0.47 \pm 0.20$ & $0.77 \pm 0.27$ & $1.06 \pm 0.23$ & $1.64 \pm 0.33$ & $11 \pm 3$ \\
    Strength         & $0.5$   & $0.87 \pm 0.33$ & $1.35 \pm 0.32$ & $1.76 \pm 0.36$ & $2.71 \pm 0.46$ & $16 \pm 3$ \\
    \hline
    SynFlow          & $0.005$ & $0.25 \pm 0.05$ & $0.39 \pm 0.10$ & $0.54 \pm 0.12$ & $0.80 \pm 0.15$ & $1.86 \pm 0.39$ \\
    SynFlow$^\ast$   & $0.01$  & $0.30 \pm 0.09$ & $0.43 \pm 0.10$ & $0.59 \pm 0.12$ & $0.83 \pm 0.16$ & $2.06 \pm 0.34$ \\
    SynFlow          & $0.05$  & $0.43 \pm 0.13$ & $0.67 \pm 0.16$ & $0.90 \pm 0.18$ & $1.26 \pm 0.20$ & $3.20 \pm 0.52$ \\
    SynFlow          & $0.1$   & $0.55 \pm 0.26$ & $0.82 \pm 0.20$ & $1.06 \pm 0.22$ & $1.40 \pm 0.22$ & $4.24 \pm 0.76$ \\
    SynFlow          & $0.5$   & $0.80 \pm 0.25$ & $1.15 \pm 0.28$ & $1.57 \pm 0.28$ & $2.20 \pm 0.35$ & $8.0 \pm 1.1$ \\
    \hline
    Random$^\ast$        & --     & $1.30 \pm 0.47$ & $1.85 \pm 0.49$ & $2.54 \pm 0.50$ & $4.04 \pm 0.65$ & $29 \pm 5$ \\
    Null Strength$^\ast$ & $0.01$ & $1.35 \pm 0.50$ & $1.93 \pm 0.53$ & $2.81 \pm 0.56$ & $4.43 \pm 0.85$ & $36 \pm 7$ \\
    Null SynFlow$^\ast$  & $0.01$ & $1.52 \pm 0.56$ & $2.22 \pm 0.61$ & $2.98 \pm 0.67$ & $4.66 \pm 0.84$ & $31 \pm 4$ \\
    \hline\hline
  \end{tabular}}
\end{table}

\section{Full-network growth}
\label{app:full_networks}
In this section we apply the growth rules to the full network, including the input and output layers.
Everything is as in Sec.~\ref{app:growth}, except that the input and output layers also start empty, that $l=100$ edges are added per step, and that strength preferential attachment uses the offset $\delta = 0.03$. The strength $s_i$ now counts all the edges of node $i$, including those to the input and output layers, and the SynFlow scores $\phi_i$ and $\psi_j$ are set to one for the input and output nodes respectively, so that $\phi_i$ sums the paths from the input layer and $\psi_j$ the paths to the output layer. Before the growth, each output node receives a seed of $l_0=3$ edges from nodes of the last hidden layer drawn at random, so that every class can be reached.

\begin{figure}[h]
  \centering
  \includegraphics[width=\textwidth]{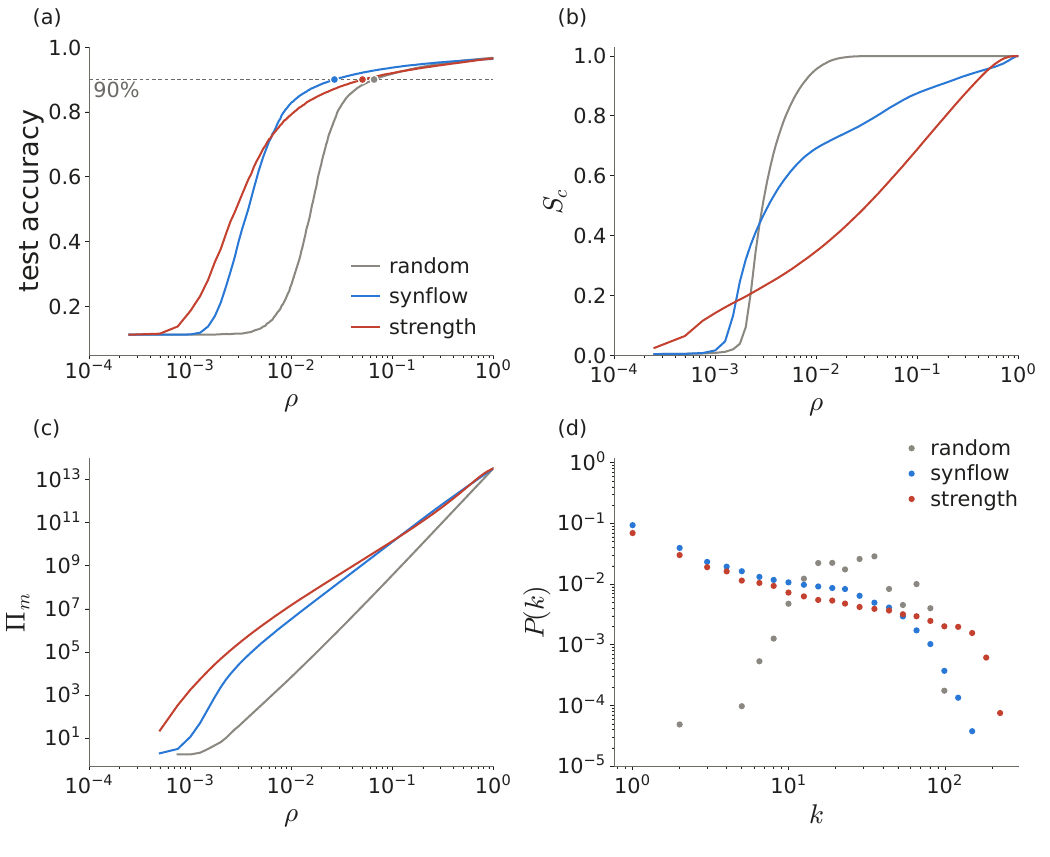}
  \caption{}
  \label{fig:full_network_grown}
\end{figure}

Results are shown in Fig.~\ref{fig:full_network_grown}. Both the performance and the connectivity results are similar to those of Sec.~\ref{app:growth}, demonstrating the ability of the method to generate efficient heterogeneous architectures from scratch.

\section{Structure and connectivity of the grown networks}
\label{app:structure}

We analyze the networks generated in the main text with the observables used for trained MLPs: the relative size $S_c$ of the largest component, computed on the hidden layers, and the number of paths $\Pi_{m}$ [Eq.~\eqref{eq:paths}] (Figs.~\ref{fig:S_delta_pas} and \ref{fig:S_delta_synflow}).

\begin{figure}[h]
  \centering
  \includegraphics[width=\textwidth]{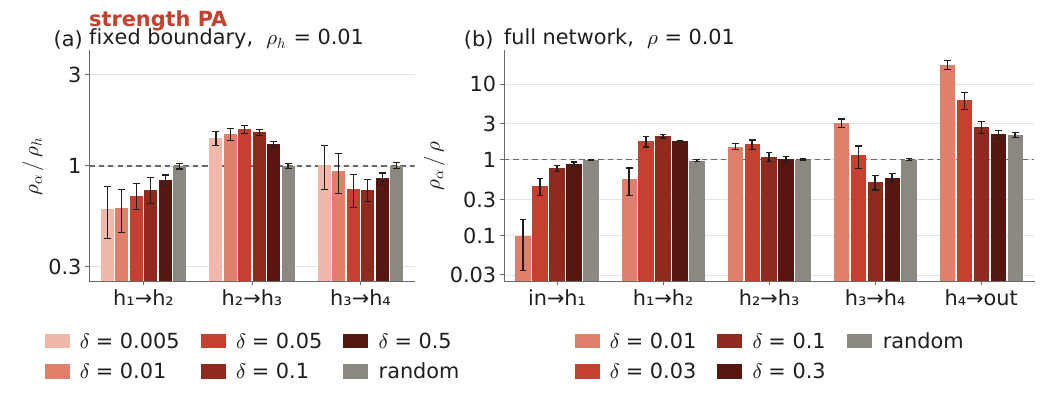}
  \caption{Layer-wise density of the networks grown by strength preferential attachment, for every offset $\delta$, and by random growth (gray). Each bar is the density $\rho_\alpha$ of a weight matrix divided by the density of the grown part of the network; the dashed line marks a uniform allocation. (a) Input and output layers fully connected and fixed, at hidden-to-hidden density $\rho = 0.01$. (b) Every weight matrix grown, at density $\rho = 0.01$, counting all edges. Bars are means over $20$ realizations, error bars are one standard deviation.}
  \label{fig:S_layer_density_pas}
\end{figure}

\begin{figure}[h]
  \centering
  \includegraphics[width=\textwidth]{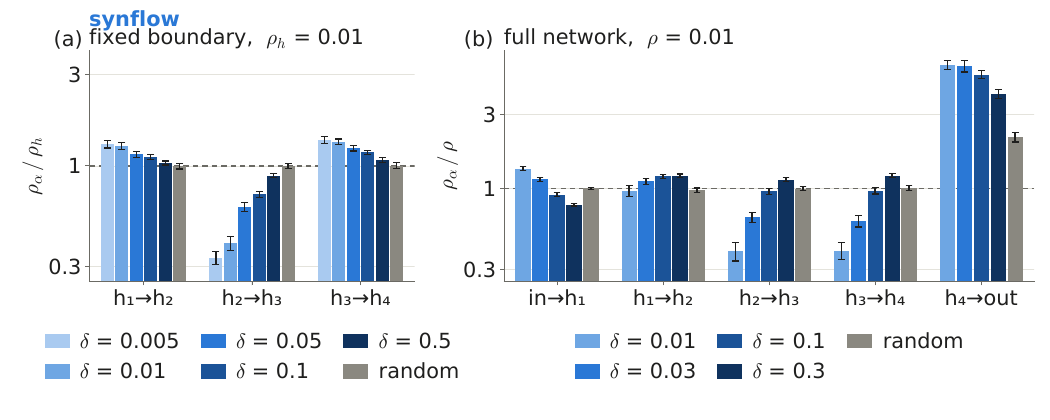}
  \caption{Same as Fig.~\ref{fig:S_layer_density_pas} for SynFlow.}
  \label{fig:S_layer_density_synflow}
\end{figure}

\paragraph*{Layer-wise density.}
Figures~\ref{fig:S_layer_density_pas} and \ref{fig:S_layer_density_synflow} show the density $\rho_\alpha$ of each weight matrix relative to that of the grown part of the network ($1$ = uniform share, as for random growth).
With fixed input and output layers, strength preferential attachment overfills the middle matrix, from hidden layer $\alpha = 2$ to $\alpha = 3$ (about $1.5$ times its share), whose nodes gain strength from two grown matrices, while SynFlow starves it ($0.40$ at $\delta = 0.01$), since its edges need flow from both sides.
When every matrix is grown, strength preferential attachment concentrates its edges towards the $10$ output nodes (input matrix $0.08$, output matrix $18$ times its share at $\delta = 0.01$), and SynFlow starves the last two hidden matrices ($0.38$).
Increasing $\delta$ brings every matrix towards its uniform share.

\paragraph*{Layer-shuffled null model.}
\label{app:growth_null}
For each grown realization, the null model has, at every step and in each grown weight matrix, the same number of edges, placed uniformly at random within the matrix; fixed input and output layers stay fully connected.
The null networks are nested: edges already present are kept, and new edges are placed uniformly among the empty entries of each matrix.
Each edge receives its birth weight from the same rule, with $k_j$ the in-degree of $j$ in the null network; the dense weights, the biases and the order of the training data are those of the grown realization, and the null networks are trained in the same way.

\begin{figure}[h]
  \centering
  \includegraphics[width=\textwidth]{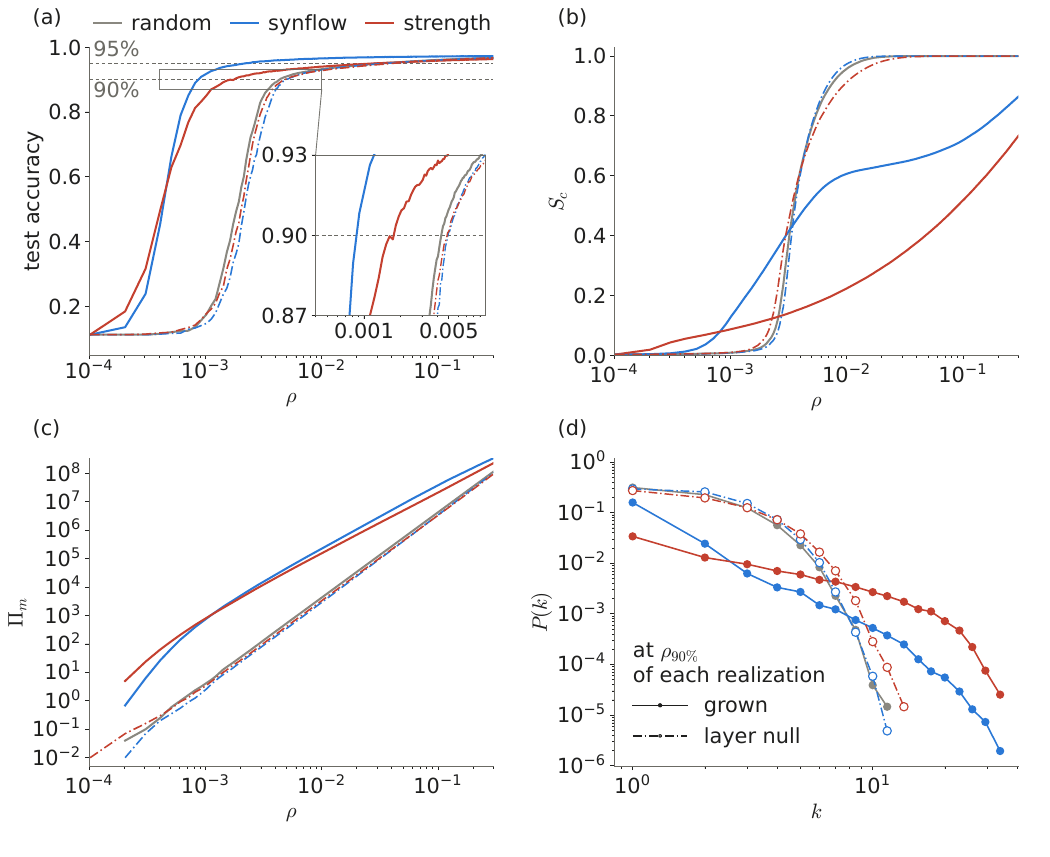}
  \caption{Layer-shuffled null models (dash-dot) of strength preferential attachment ($\delta = 0.01$, red) and SynFlow ($\delta = 0.01$, blue), compared with the grown networks (solid) and random growth (gray). The network has $m = 4$ hidden layers of $256$ nodes; the input and output layers are fully connected and fixed, and $\rho$ is the fraction of the $3 \times 256^2$ possible hidden-to-hidden edges that are present.
(a) Test accuracy on MNIST as a function of $\rho$ (inset: $90\%$ crossings).
(b) Fraction $S_c$ of the $4 \times 256$ hidden nodes in the largest connected component.
(c) Number $\Pi_m$ of directed paths from the first to the last hidden layer, averaged over all realizations, including those without any path.
(a)--(c): lines show means over $100$ realizations.
(d) Degree distribution $P(k)$, where $k$ is the number of hidden-to-hidden edges of a hidden node, each realization taken at its own density $\rho_{90\%}$, the density at which it reaches $90\%$ test accuracy; degrees of the $100$ realizations pooled into logarithmic bins, $P(k)$ being the fraction of all hidden nodes per unit degree.}
  \label{fig:S_null}
\end{figure}

\paragraph*{Results of the null model.}
The null models lose the whole advantage of both rules (Fig.~\ref{fig:S_null}): accuracy, largest component, number of paths and degree distribution all fall onto, or slightly below, those of random growth, so the gain comes from the arrangement of the edges within each matrix, not from their allocation among matrices.

\section{Statistics}
\label{app:stats}
Unless stated otherwise, curves show the mean over networks or realizations. Where shaded areas are drawn (Figs.~\ref{fig:S_widths}, \ref{fig:S_delta_pas} and \ref{fig:S_delta_synflow}), they show $\pm 1$ standard deviation; on logarithmic axes, a band is cut where the mean minus one standard deviation is not positive. In Figs.~\ref{fig:full_network_grown} and \ref{fig:S_null}, curves have no band. The number of paths $\Pi_m$ is averaged over all networks or realizations, including those without any path. Characteristic densities, such as $\rho_c$ or $\rho_{90\%}$, are computed for each network or realization and given as mean $\pm$ standard deviation. Errors on fitted parameters and on the crossings of random layered networks are standard errors.

\nolinenumbers
\clearpage
\nolinenumbers
\begin{small}
\bibliography{converted_to_latex.bib}
\end{small}

%% file: biblio.bib
@article{Martin2021,
  author  = {Martin, Charles H. and Mahoney, Michael W.},
  title   = {Implicit self-regularization in deep neural networks: {E}vidence from random matrix theory and implications for learning},
  journal = {J. Mach. Learn. Res.},
  volume  = {22},
  number  = {165},
  pages   = {165},
  year    = {2021},
  url     = {https://jmlr.org/papers/v22/20-410.html},
  eprint  = {1810.01075},
  archivePrefix = {arXiv}
}

@article{Price1976,
  author  = {de Solla Price, Derek J.},
  title   = {A general theory of bibliometric and other cumulative advantage processes},
  journal = {J. Am. Soc. Inf. Sci.},
  volume  = {27},
  number  = {5},
  pages   = {292--306},
  year    = {1976},
  doi     = {10.1002/asi.4630270505}
}

@article{Barabasi1999,
  author  = {Barab{\'a}si, Albert-L{\'a}szl{\'o} and Albert, R{\'e}ka},
  title   = {Emergence of scaling in random networks},
  journal = {Science},
  volume  = {286},
  number  = {5439},
  pages   = {509--512},
  year    = {1999},
  doi     = {10.1126/science.286.5439.509}
}

@article{Dorogovtsev2000PRL,
  author  = {Dorogovtsev, Sergey N. and Mendes, Jos{\'e} F. F. and Samukhin, Alexander N.},
  title   = {Structure of growing networks with preferential linking},
  journal = {Phys. Rev. Lett.},
  volume  = {85},
  number  = {21},
  pages   = {4633--4636},
  year    = {2000},
  doi     = {10.1103/PhysRevLett.85.4633}
}

@article{Krapivsky2000,
  author  = {Krapivsky, Pavel L. and Redner, Sidney and Leyvraz, Fran{\c{c}}ois},
  title   = {Connectivity of growing random networks},
  journal = {Phys. Rev. Lett.},
  volume  = {85},
  number  = {21},
  pages   = {4629--4632},
  year    = {2000},
  doi     = {10.1103/PhysRevLett.85.4629}
}

@article{Barrat2004,
  author  = {Barrat, Alain and Barth{\'e}lemy, Marc and Vespignani, Alessandro},
  title   = {Weighted evolving networks: {C}oupling topology and weight dynamics},
  journal = {Phys. Rev. Lett.},
  volume  = {92},
  number  = {22},
  pages   = {228701},
  year    = {2004},
  doi     = {10.1103/PhysRevLett.92.228701}
}

@article{Feng2024,
  author  = {Feng, Fan and Hou, Lu and She, Qi and Chan, Rosa H. M. and Kwok, James T.},
  title   = {Power law in deep neural networks: {S}parse network generation and continual learning with preferential attachment},
  journal = {IEEE Trans. Neural Netw. Learn. Syst.},
  volume  = {35},
  number  = {7},
  pages   = {8999--9013},
  year    = {2024},
  doi     = {10.1109/TNNLS.2022.3217403}
}

@inproceedings{Xie2019,
  author    = {Xie, Saining and Kirillov, Alexander and Girshick, Ross and He, Kaiming},
  title     = {Exploring randomly wired neural networks for image recognition},
  booktitle = {Proceedings of the {IEEE/CVF} International Conference on Computer Vision ({ICCV})},
  pages     = {1284--1293},
  publisher = {IEEE},
  year      = {2019},
  doi       = {10.1109/ICCV.2019.00137}
}

@inproceedings{You2020,
  author    = {You, Jiaxuan and Leskovec, Jure and He, Kaiming and Xie, Saining},
  title     = {Graph structure of neural networks},
  booktitle = {Proceedings of the 37th International Conference on Machine Learning ({ICML})},
  series    = {Proceedings of Machine Learning Research},
  volume    = {119},
  pages     = {10881--10891},
  publisher = {PMLR},
  year      = {2020},
  url       = {https://proceedings.mlr.press/v119/you20b.html}
}

@misc{Yao2025,
  author        = {Yao, Qihang and Dovrolis, Constantine},
  title         = {Gradual Capacity Growth for Sparse Network Discovery},
  year          = {2025},
  eprint        = {2509.25665},
  archivePrefix = {arXiv},
  primaryClass  = {cs.LG}
}

@article{Testolin2020,
  author  = {Testolin, Alberto and Piccolini, Michele and Suweis, Samir},
  title   = {Deep learning systems as complex networks},
  journal = {J. Complex Netw.},
  volume  = {8},
  number  = {1},
  pages   = {cnz018},
  year    = {2020},
  doi     = {10.1093/comnet/cnz018}
}

@article{Zambra2020,
  author  = {Zambra, Matteo and Maritan, Amos and Testolin, Alberto},
  title   = {Emergence of network motifs in deep neural networks},
  journal = {Entropy},
  volume  = {22},
  number  = {2},
  pages   = {204},
  year    = {2020},
  doi     = {10.3390/e22020204}
}

@article{Scabini2023,
  author  = {Scabini, Leonardo F. S. and Bruno, Odemir M.},
  title   = {Structure and performance of fully connected neural networks: {E}merging complex network properties},
  journal = {Physica A},
  volume  = {615},
  pages   = {128585},
  year    = {2023},
  doi     = {10.1016/j.physa.2023.128585}
}

@inproceedings{LaMalfa2021,
  author    = {La Malfa, Emanuele and La Malfa, Gabriele and Nicosia, Giuseppe and Latora, Vito},
  title     = {Characterizing learning dynamics of deep neural networks via complex networks},
  booktitle = {2021 {IEEE} 33rd International Conference on Tools with Artificial Intelligence ({ICTAI})},
  pages     = {344--351},
  publisher = {IEEE},
  year      = {2021},
  eprint    = {2110.02628},
  archivePrefix = {arXiv}
}

@article{Stier2019,
  author  = {Stier, Julian and Granitzer, Michael},
  title   = {Structural analysis of sparse neural networks},
  journal = {Procedia Comput. Sci.},
  volume  = {159},
  pages   = {107--116},
  year    = {2019},
  doi     = {10.1016/j.procs.2019.09.165}
}

@inproceedings{LeCun1990,
  author    = {LeCun, Yann and Denker, John S. and Solla, Sara A.},
  title     = {Optimal brain damage},
  booktitle = {Advances in Neural Information Processing Systems 2},
  editor    = {Touretzky, David S.},
  pages     = {598--605},
  publisher = {Morgan Kaufmann},
  year      = {1990}
}

@inproceedings{Hassibi1993,
  author    = {Hassibi, Babak and Stork, David G.},
  title     = {Second order derivatives for network pruning: {O}ptimal {B}rain {S}urgeon},
  booktitle = {Advances in Neural Information Processing Systems 5},
  editor    = {Hanson, Stephen J. and Cowan, Jack D. and Giles, C. Lee},
  pages     = {164--171},
  publisher = {Morgan Kaufmann},
  address   = {San Mateo, CA},
  year      = {1993}
}

@inproceedings{Han2015,
  author    = {Han, Song and Pool, Jeff and Tran, John and Dally, William},
  title     = {Learning both weights and connections for efficient neural network},
  booktitle = {Advances in Neural Information Processing Systems 28},
  pages     = {1135--1143},
  publisher = {Curran Associates},
  year      = {2015}
}

@inproceedings{Frankle2019,
  author    = {Frankle, Jonathan and Carbin, Michael},
  title     = {The lottery ticket hypothesis: {F}inding sparse, trainable neural networks},
  booktitle = {7th International Conference on Learning Representations ({ICLR})},
  year      = {2019},
  url       = {https://openreview.net/forum?id=rJl-b3RcF7},
  eprint    = {1803.03635},
  archivePrefix = {arXiv}
}

@article{Mocanu2018,
  author  = {Mocanu, Decebal Constantin and Mocanu, Elena and Stone, Peter and Nguyen, Phuong H. and Gibescu, Madeleine and Liotta, Antonio},
  title   = {Scalable training of artificial neural networks with adaptive sparse connectivity inspired by network science},
  journal = {Nat. Commun.},
  volume  = {9},
  pages   = {2383},
  year    = {2018},
  doi     = {10.1038/s41467-018-04316-3}
}

@inproceedings{Evci2020,
  author    = {Evci, Utku and Gale, Trevor and Menick, Jacob and Castro, Pablo Samuel and Elsen, Erich},
  title     = {Rigging the lottery: {M}aking all tickets winners},
  booktitle = {Proceedings of the 37th International Conference on Machine Learning ({ICML})},
  series    = {Proceedings of Machine Learning Research},
  volume    = {119},
  pages     = {2943--2952},
  publisher = {PMLR},
  year      = {2020},
  url       = {https://proceedings.mlr.press/v119/evci20a.html}
}

@inproceedings{Lee2019,
  author    = {Lee, Namhoon and Ajanthan, Thalaiyasingam and Torr, Philip H. S.},
  title     = {{SNIP}: {S}ingle-shot network pruning based on connection sensitivity},
  booktitle = {7th International Conference on Learning Representations ({ICLR})},
  year      = {2019},
  eprint    = {1810.02340},
  archivePrefix = {arXiv}
}

@inproceedings{Tanaka2020,
  author    = {Tanaka, Hidenori and Kunin, Daniel and Yamins, Daniel L. K. and Ganguli, Surya},
  title     = {Pruning neural networks without any data by iteratively conserving synaptic flow},
  booktitle = {Advances in Neural Information Processing Systems 33},
  pages     = {6377--6389},
  publisher = {Curran Associates},
  year      = {2020}
}

@inproceedings{Patil2021,
  author    = {Patil, Shreyas Malakarjun and Dovrolis, Constantine},
  title     = {{PHEW}: {C}onstructing sparse networks that learn fast and generalize well without training data},
  booktitle = {Proceedings of the 38th International Conference on Machine Learning ({ICML})},
  series    = {Proceedings of Machine Learning Research},
  volume    = {139},
  pages     = {8432--8442},
  publisher = {PMLR},
  year      = {2021},
  eprint    = {2010.11354},
  archivePrefix = {arXiv}
}

@inproceedings{Frankle2021,
  author    = {Frankle, Jonathan and Dziugaite, Gintare Karolina and Roy, Daniel M. and Carbin, Michael},
  title     = {Pruning neural networks at initialization: {W}hy are we missing the mark?},
  booktitle = {9th International Conference on Learning Representations ({ICLR})},
  year      = {2021},
  eprint    = {2009.08576},
  archivePrefix = {arXiv}
}

@article{daSilva2000,
  author  = {da Silva, C. R. and Lyra, M. L. and Viswanathan, G. M.},
  title   = {Boundary condition dependence of cluster size ratios in random percolation},
  journal = {Int. J. Mod. Phys. C},
  volume  = {11},
  number  = {07},
  pages   = {1411--1415},
  year    = {2000},
  doi     = {10.1142/S0129183100001231}
}

@article{newman2001,
  author  = {Newman, M. E. J. and Ziff, R. M.},
  title   = {Fast {M}onte {C}arlo algorithm for site or bond percolation},
  journal = {Phys. Rev. E},
  volume  = {64},
  number  = {1},
  pages   = {016706},
  year    = {2001},
  doi     = {10.1103/PhysRevE.64.016706}
}

@article{soderberg2002,
  author  = {S{\"o}derberg, Bo},
  title   = {General formalism for inhomogeneous random graphs},
  journal = {Phys. Rev. E},
  volume  = {66},
  number  = {6},
  pages   = {066121},
  year    = {2002},
  doi     = {10.1103/PhysRevE.66.066121}
}

@article{bollobas2007,
  author  = {Bollob{\'a}s, B{\'e}la and Janson, Svante and Riordan, Oliver},
  title   = {The phase transition in inhomogeneous random graphs},
  journal = {Random Struct. Algorithms},
  volume  = {31},
  number  = {1},
  pages   = {3--122},
  year    = {2007},
  doi     = {10.1002/rsa.20168}
}


%% file: converted_to_latex.bib
@article{Bassett2017,
  author  = {Bassett, Danielle S. and Sporns, Olaf},
  title   = {Network neuroscience},
  journal = {Nat. Neurosci.},
  volume  = {20},
  number  = {3},
  pages   = {353--364},
  year    = {2017},
  doi     = {10.1038/nn.4502}
}

@article{Presigny2022,
  author  = {Presigny, Charley and {De Vico Fallani}, Fabrizio},
  title   = {Colloquium: Multiscale modeling of brain network organization},
  journal = {Rev. Mod. Phys.},
  volume  = {94},
  pages   = {031002},
  year    = {2022},
  doi     = {10.1103/RevModPhys.94.031002}
}

@article{Weinrib1983,
  author  = {Weinrib, Abel and Halperin, B. I.},
  title   = {Critical phenomena in systems with long-range-correlated quenched disorder},
  journal = {Phys. Rev. B},
  volume  = {27},
  number  = {1},
  pages   = {413--427},
  year    = {1983},
  doi     = {10.1103/PhysRevB.27.413}
}

@article{Gallos2012,
  author  = {Gallos, Lazaros K. and Makse, Hern{\'a}n A. and Sigman, Mariano},
  title   = {A small world of weak ties provides optimal global integration
             of self-similar modules in functional brain networks},
  journal = {Proc. Natl. Acad. Sci. U.S.A.},
  volume  = {109},
  number  = {8},
  pages   = {2825--2830},
  year    = {2012},
  doi     = {10.1073/pnas.1106612109}
}

@article{lecun1998gradient,
  title   = {Gradient-based learning applied to document recognition},
  author  = {LeCun, Yann and Bottou, L{\'e}on and Bengio, Yoshua and Haffner, Patrick},
  journal = {Proceedings of the IEEE},
  volume  = {86},
  number  = {11},
  pages   = {2278--2324},
  year    = {1998}
}

@inproceedings{evci2022gradient,
  author    = {Evci, Utku and Ioannou, Yani and Keskin, Cem and Dauphin, Yann},
  title     = {Gradient Flow in Sparse Neural Networks and How Lottery Tickets Win},
  booktitle = {Proceedings of the AAAI Conference on Artificial Intelligence},
  volume    = {36},
  number    = {6},
  pages     = {6577--6586},
  year      = {2022},
  doi       = {10.1609/aaai.v36i6.20611}
}

@book{brouwer2012spectra,
  author    = {Brouwer, Andries E. and Haemers, Willem H.},
  title     = {Spectra of Graphs},
  series    = {Universitext},
  publisher = {Springer},
  address   = {New York, NY},
  year      = {2012},
  doi       = {10.1007/978-1-4614-1939-6}
}

@book{stauffer1994introduction,
  author    = {Stauffer, Dietrich and Aharony, Amnon},
  title     = {Introduction to Percolation Theory},
  edition   = {2nd (revised)},
  publisher = {Taylor \& Francis},
  address   = {London},
  year      = {1994},
  isbn      = {978-0-7484-0253-3}
}

@article{Margolina1982,
  author  = {Margolina, A. and Herrmann, H. J. and Stauffer, D.},
  title   = {Size of largest and second largest cluster in random percolation},
  journal = {Phys. Lett. A},
  volume  = {93},
  number  = {2},
  pages   = {73--75},
  year    = {1982},
  doi     = {10.1016/0375-9601(82)90219-5}
}

@article{Binder1981,
  author  = {Binder, K.},
  title   = {Finite size scaling analysis of {I}sing model block distribution functions},
  journal = {Z. Phys. B},
  volume  = {43},
  number  = {2},
  pages   = {119--140},
  year    = {1981},
  doi     = {10.1007/BF01293604}
}

@article{stauffer2003efficient,
  author  = {Stauffer, Dietrich and Aharony, Amnon and da Fontoura Costa, Luciano and Adler, Joan},
  title   = {Efficient {Hopfield} pattern recognition on a scale-free neural network},
  journal = {The European Physical Journal B},
  volume  = {32},
  number  = {3},
  pages   = {395--399},
  year    = {2003},
  doi     = {10.1140/epjb/e2003-00114-7}
}

@article{NewmanStrogatzWatts2001,
  author  = {Newman, M. E. J. and Strogatz, S. H. and Watts, D. J.},
  title   = {Random graphs with arbitrary degree distributions and their applications},
  journal = {Phys. Rev. E},
  volume  = {64},
  number  = {2},
  pages   = {026118},
  year    = {2001},
  doi     = {10.1103/PhysRevE.64.026118}
}

@article{Do2023,
  author  = {Do, Tuan Anh and Erde, Joshua and Kang, Mihyun and Missethan, Michael},
  title   = {Component Behaviour and Excess of Random Bipartite Graphs Near the Critical Point},
  journal = {Electron. J. Combin.},
  volume  = {30},
  number  = {3},
  pages   = {P3.7},
  year    = {2023},
  doi     = {10.37236/11065}
}

@article{Clauset2009,
  author  = {Clauset, Aaron and Shalizi, Cosma Rohilla and Newman, M. E. J.},
  title   = {Power-Law Distributions in Empirical Data},
  journal = {SIAM Rev.},
  volume  = {51},
  number  = {4},
  pages   = {661--703},
  year    = {2009},
  doi     = {10.1137/070710111}
}

@article{torres2004influence,
  author  = {Torres, Joaqu{\'i}n J. and Mu{\~n}oz, Miguel A. and Marro, Joaqu{\'i}n and Garrido, Pedro L.},
  title   = {Influence of topology on the performance of a neural network},
  journal = {Neurocomputing},
  volume  = {58--60},
  pages   = {229--234},
  year    = {2004},
  doi     = {10.1016/j.neucom.2004.01.048}
}

@article{Kang2025,
  author  = {Kang, Chris and Moore, Jasmine A. and Robertson, Samuel and
             Wilms, Matthias and Towlson, Emma K. and Forkert, Nils D.},
  title   = {Structural network measures reveal the emergence of heavy-tailed
             degree distributions in lottery ticket multilayer perceptrons},
  journal = {Neural Netw.},
  volume  = {187},
  pages   = {107308},
  year    = {2025},
  doi     = {10.1016/j.neunet.2025.107308}
}

@inproceedings{Gurbuzbalaban2021,
  author    = {G{\"u}rb{\"u}zbalaban, Mert and {\c{S}}im{\c{s}}ekli, Umut and Zhu, Lingjiong},
  title     = {The Heavy-Tail Phenomenon in {SGD}},
  booktitle = {Proceedings of the 38th International Conference on Machine Learning},
  series    = {Proceedings of Machine Learning Research},
  volume    = {139},
  pages     = {3964--3975},
  year      = {2021}
}

@article{Martin2021NatCom,
  author  = {Martin, Charles H. and Peng, Tongsu and Mahoney, Michael W.},
  title   = {Predicting trends in the quality of state-of-the-art neural
             networks without access to training or testing data},
  journal = {Nat. Commun.},
  volume  = {12},
  pages   = {4122},
  year    = {2021},
  doi     = {10.1038/s41467-021-24025-8}
}

@inproceedings{Bellec2018DeepR,
  author    = {Bellec, Guillaume and Kappel, David and Maass, Wolfgang and
               Legenstein, Robert},
  title     = {Deep Rewiring: Training very sparse deep networks},
  booktitle = {6th International Conference on Learning Representations (ICLR)},
  year      = {2018},
  eprint    = {1711.05136},
  archivePrefix = {arXiv},
  url       = {https://arxiv.org/abs/1711.05136}
}

@inproceedings{Zhang2024CHT,
  author    = {Zhang, Yingtao and Zhao, Jialin and Wu, Wenjing and
               Muscoloni, Alessandro and Cannistraci, Carlo Vittorio},
  title     = {Epitopological learning and {Cannistraci-Hebb} network shape
               intelligence brain-inspired theory for ultra-sparse advantage
               in deep learning},
  booktitle = {The Twelfth International Conference on Learning Representations (ICLR)},
  year      = {2024},
  url       = {https://iclr.cc/virtual/2024/poster/18058}
}

@article{sulyok,
  author  = {Sulyok, Bendeg{\'u}z and Palla, Gergely and Radicchi, Filippo and Fortunato, Santo},
  title   = {Robustness in sparse artificial neural networks trained with adaptive topology},
  journal = {Sci. Rep.},
  year    = {2026},
  doi     = {10.1038/s41598-026-68388-8},
}

@article{nicosia,
  author  = {Nicosia, Vincenzo and V{\'e}rtes, Petra E. and Schafer, William R. and Latora, Vito and Bullmore, Edward T.},
  title   = {Phase transition in the economically modeled growth of a cellular nervous system},
  journal = {Proc. Natl. Acad. Sci. U.S.A.},
  volume  = {110},
  number  = {19},
  pages   = {7880--7885},
  year    = {2013},
  doi     = {10.1073/pnas.1300753110},
}

@article{Fallani,
  author  = {De Vico Fallani, Fabrizio and Rolland, Thibault},
  title   = {Economical representation of spatial networks},
  journal = {PNAS Nexus},
  volume  = {4},
  number  = {7},
  pages   = {pgaf203},
  year    = {2025},
  doi     = {10.1093/pnasnexus/pgaf203},
}

@article{damicelli,
  author  = {Damicelli, Fabrizio and Hilgetag, Claus C. and Goulas, Alexandros},
  title   = {Brain connectivity meets reservoir computing},
  journal = {PLoS Comput. Biol.},
  volume  = {18},
  number  = {11},
  pages   = {e1010639},
  year    = {2022},
  doi     = {10.1371/journal.pcbi.1010639},
}

@misc{hoefler2021sparsitydeeplearningpruning,
      title={Sparsity in Deep Learning: Pruning and growth for efficient inference and training in neural networks}, 
      author={Torsten Hoefler and Dan Alistarh and Tal Ben-Nun and Nikoli Dryden and Alexandra Peste},
      year={2021},
      eprint={2102.00554},
      archivePrefix={arXiv},
      primaryClass={cs.LG},
      url={https://arxiv.org/abs/2102.00554}, 
}

@article{Dorogovtsev2001,
  author  = {Dorogovtsev, S. N. and Mendes, J. F. F. and Samukhin, A. N.},
  title   = {Giant strongly connected component of directed networks},
  journal = {Phys. Rev. E},
  volume  = {64},
  pages   = {025101},
  year    = {2001},
  doi     = {10.1103/PhysRevE.64.025101}
}

@article{Akarca2021,
  author  = {Akarca, Danyal and V{\'e}rtes, Petra E. and Bullmore, Edward T. and {the CALM team} and Astle, Duncan E.},
  title   = {A generative network model of neurodevelopmental diversity in structural brain organization},
  journal = {Nat. Commun.},
  volume  = {12},
  pages   = {4216},
  year    = {2021},
  doi     = {10.1038/s41467-021-24430-z}
}
